\documentclass[10pt,reqno]{amsart}
\usepackage{graphicx}
\usepackage{indentfirst,csquotes}
\usepackage{cite}

\usepackage{amssymb,amsthm,amsmath}
\usepackage{xcolor,paralist,hyperref,titlesec,fancyhdr,etoolbox}

\makeatletter
\def\subsection{\@startsection{subsection}{2}{\z@}%
  {-3.25ex\@plus -1ex \@minus -.2ex}%
  {1.5ex \@plus .2ex}%
  {\normalfont\bfseries}}
\makeatother

\usepackage{subfigure}

\titleformat{\section}[block]
{\normalfont\Large\bfseries\centering}
{\thesection}{10pt}{}
\titlespacing*{\section}{0pt}{0ex}{0ex}

\hypersetup{ colorlinks=true, linkcolor=black, filecolor=black, urlcolor=black }

\usepackage{lipsum}

\begin{document}

\title{On the periodic stability of oscillatory squeezing flow in an anisotropic porous medium} %%%%%%%%%%%%
\author[Initial Surname]{Sanchita Pramanik$^{1}$ and Timir Karmakar$^{1}$}
\date{\today}
\address{$^{1}$Department of Mathematics, National Institute of Technology Meghalaya, Sohra-793108, Meghalaya, India}
\email{sanchita000.sp@gmail.com,tkarmakar@nitm.ac.in}
\maketitle

\let\thefootnote\relax

\begin{abstract}
We investigate transient squeeze-film flows in a thin, porous gap bounded by two impermeable, parallel flat surfaces, with the lower plate fixed and the upper plate acting as a piston undergoing periodic oscillatory motion, while accounting for inertial effects. The porous medium is assumed to be anisotropic, with its porosity and permeability varying in response to the oscillatory compression, while the solid skeleton remains essentially undeformed. We solve the transient squeezing problem numerically and employ a regular perturbation method for small oscillation frequencies, treating frequency as the perturbation parameter. The oscillatory squeezing response exhibits a phase lag between the oscillatory gap height and the hydrodynamic force during the compression and decompression phases, which leads to the development of a hysteresis loop. The presence of an anisotropic porous medium plays an important role in controlling periodic stability and energy dissipation due to the increased resistance it provides. The convergence is faster when the vertical permeability is larger than the horizontal permeability. The present study provides insight into the influence of anisotropic porous media on stabilizing the system and facilitating energy dissipation during oscillatory squeeze-flow dynamics, with potential applications in biological, biomechanical, tribological, and engineering systems.
\end{abstract} %%%%%%%%%

 \section{Introduction} \label{Introduction}

In squeeze flow, a viscous fluid confined within a narrow gap is compressed as one or both boundaries move either steadily or oscillate with time. Such flows are commonly encountered in a wide range of industrial and biological systems. In aeroengines, thin lubricant films are periodically squeezed to generate hydrodynamic pressure that provides damping to the rotor bearing system \cite{Zhou2020analysis,Lang2021theoretical}.  In the case of a human knee joint, the synovial fluid confined between the articular cartilage acts as a shock absorber that distributes the load, reduces the friction, and protects the joint from overloading \cite{Karmakar2018squeeze,Lang2019theoretical,Lang2021theoretical}. Squeeze-film flow is also of considerable importance in brain biomechanics. During a sudden external impact to the head, the cerebrospinal fluid (CSF) confined within the narrow spaces surrounding the brain undergoes squeeze-driven motion as it is forced to flow from one compartment to another. This transient microflow helps the brain move with the skull, cushions it against excessive loads, and prevents brain injury \cite{Lang2017exact, Lang2024modeling}.

Classical squeeze-film theory has been focused primarily on the fluid flow between impermeable surfaces, but in many practical situations it involves porous media. The permeability-induced change in pressure distribution during squeezing essentially alters the flow dynamics by the inclusion of porous media. Consequently, squeeze-film flow in porous media has attracted considerable attention in recent years owing to its broad range of engineering and biomedical applications \cite{Koeller1984biomechanical, Johannessen2004intervertebral, Venerus2018squeeze}. This interest is particularly pronounced for oscillatory squeezing flows in porous media, in which one or both confining surfaces undergo periodic oscillations, giving rise to time-dependent flow and pressure fields. For instance, when a certain load is applied on a rotating machine, it causes vibration in the journal bearings where the oil film is periodically squeezed \cite{Zhang2019vibration}. Another example is the periodic squeezing in the human knee joint, where the synovial fluid gets periodically squeezed during daily walking and running \cite{Liao2020coupled,Lang2021theoretical}. The cyclic compression of the spine during daily activities, walking, or exposure to whole-body vibrations in vehicle seats is another example of an oscillatory squeezing process. This periodic pumping mechanism is essential for the transport of nutrients in the intervertebral disc and is associated with disc health under repetitive loading. Oscillatory squeeze flow through porous media has been extensively investigated by several researchers using theoretical, numerical, and experimental approaches, considering both deformable and rigid porous media (see \cite{Stefan1875versuche,Lang2019theoretical,Lang2021theoretical,Zhu2019experimental,Jackson1963study,Kuzma1964magnetohydrodynamic,Weinbaum1985inertial,Wang1976squeezing,Moss2011highly,Grimm1976squeezing,Phan1987squeeze,Zueco2010network,Munawar2012three,Azimi2015heat,Gardiner2007solute,Kameo2008transient,Urciuolo2008effect,Vaughan2013poroelastic}). These studies revealed that rapid loading induces higher fluid velocities concentrated primarily near the surface, with slower loading producing relatively moderate fluid velocities that extend deeper into the porous medium.

Squeezing flows within a porous medium occur in many everyday and industrial situations, such as testing soft biological tissue, removing water from materials, or squeezing absorbent products. In all these cases, a squishy network filled with fluid made of things like fibers or grains gets compressed by an external force. The resulting internal fluid pressure not only resists the applied load but also drives fluid transport out of the compressed region. The interplay between the two resistance mechanisms, i.e., the elastic resistance of the solid skeleton and the viscous (Darcy) resistance to the fluid expulsion, determines which limiting region governs the response. In highly compressible porous media, external loading induces significant deformation to the solid skeleton, resulting in changes to both the geometry of the porous matrix and the pore structure. Such poroelastic behavior has been extensively investigated by  Fiori et al. \cite{Fiori2023flow}, MacMinn et al. \cite{Macminn2016large}, and Worster \cite{Worster2024squishy}. In contrast, for weakly compressible or nearly rigid porous media, the overall control volume remains essentially unchanged under compression. In this case, the applied loading primarily alters the pore structure, leading to changes in porosity and permeability, while macroscopic geometry is assumed to remain fixed \cite{Lang2019theoretical,Lang2021theoretical}. Examples of the former class include plant and animal tissues, hydrogels, soils, and household sponges, all of which undergo significant deformation of the solid skeleton under mechanical loading \cite{Worster2024squishy,Macminn2016large,Fiori2023flow}. In contrast, the latter class comprises porous materials whose solid control volume remains nearly unchanged during compression while their porosity and permeability evolve. Representative examples include soft fibrous porous media, human articular cartilage in the knee joint, the endothelial glycocalyx layer (EGL), and the fibrous porous layer lining the inner surface of blood vessels, packed granular materials, fresh powder snow, compacted quartz sand, and the beds of zeolite or catalyst pellets in chemical reactors, where rigid pellets rearrange under applied pressure, reducing the volume fraction and permeability without deforming the solid matrix \cite{Zhu2017examination,Feng2000lubrication,Fu2013mechano,Mow1984fluid,Ateshian1995theoretical,Ateshian1998role,Pascovici2009squeeze,Bear2013dynamics,Goren2010pore,Schutjens1991experimental,Sharma2001determination,Wu2005dynamic,Wu2004red,Wu2011comprehensive,Wu2017biphasic,Lang2021theoretical}. For the latter case, Feng and Weinbaum \cite{Feng2000lubrication} considered the endothelial glycocalyx layer (EGL) as a fibrous porous medium, and red blood cells were modeled as a rigid planar surface. The pore fluid pressure provides the main support for the hydrodynamic load as the planar surface slides over the porous layer. The main mechanism of the lift generation is the reduction of the Darcy permeability due to compression, which leads to a significant increase of the pore-fluid pressure in the porous layer. Similarly, pressurization of interstitial fluid plays an important role in load support during compression in human articular cartilage. Experimental and theoretical studies have shown that under compressive loading, approximately $90\%$ of the applied load is supported by the pore-fluid pressure, with the remaining $10\%$ supported by the solid matrix \cite{Mow1984fluid,Ateshian1995theoretical,Ateshian1998role,Mccutchen1959mechanism,Mccutchen1962frictional}. In both cases, compression mainly affects the pore structure, so the permeability changes considerably, and the solid skeleton deforms only slightly. This response is most clearly characterized by the ratio $\sigma_{s}/p$, where $p$ denotes the pore-fluid pressure and $\sigma_{s}$ denotes the characteristic normal stress generated by elastic compression of the fibers. While the geometric properties of the pore space, such as porosity and permeability, change as a result of oscillatory compression, we assume that the oscillation amplitude is low and that the solid matrix of the porous medium experiences no intrinsic deformation. This is because the normal stresses arising from the elastic compression of the fibers forming the solid skeleton are negligible compared with the pressure forces generated by the imbibed fluid within the porous layers. In other words, the porous medium is a highly compliant structure whose mechanical response is controlled predominantly by the fluid phase. For the current context, we assume $\sigma_{s}\ll p.$  In view of this, the solid elements that make up the matrix, such as porous fibers or grains, retain their volume and shape. Because of this, any change in the porous medium's total volume is solely attributable to changes in the pore volume rather than the solid matrix's actual deformation. In the present model, compression is assumed to alter the pore geometry by changing permeability and porosity, while the solid phase undergoes negligible deformation. Here we assume permeability $K=K(\phi)$, where $\phi=V_{\rm{pore}}/V_{\rm{total}}$, the porosity is defined as the ratio of the pore volume $V_{\rm{pore}}$ to the total volume $V_{\rm{total}}$ of the porous medium. The effect of compression on the permeability of porous media has been widely studied in the literature. The fundamental relationship between porosity and permeability in a packed bed of rigid particles, without significant deformation of the constituent grains, is given by the classical Kozeny-Carman relationship, $\frac{K}{a^{2}}=C\frac{\phi^{3}}{(1-\phi)^{2}},$ where $C$ the Kozeny constant depends on the tortuosity of the medium and $a$ is the fiber diameter \cite{Kozeny1927ueber,Carman1937fluid}.  The Kozeny-Carman relationship gives a simple permeability-porosity connection for stiff porous media, but it is limited in its generalization to compressible porous materials.

In the present context, we focus on findings related to randomly oriented fibrous porous media. Notable contributions in this regard include the studies of Jackson and James \cite{Jackson1986permeability}, Van der Westhuizen and Du Plessis \cite{Van1996attempt}, Zhu \textit{et al.} \cite{Zhu2017examination}, Lang \textit{et al.} \cite{Lang2021theoretical}, which examine how compression-induced changes influence the permeability of the medium. To mention a few, Jackson and James \cite{Jackson1986permeability} relationship $$\frac{K}{a^{2}}=\frac{3}{20(1-\phi)} \left(-\ln(1-\phi)-0.931 +O((\ln(1-\phi))^{-1})\right),$$ Van der Westhuizen and Du Plessis \cite{Van1996attempt} relationship for the flow parallel to the arrays with randomly distributed parallel rods $$\frac{K}{a^{2}}=\frac{(5.299-2.157 \phi) \phi^{2}}{48 (1-\phi)^{2}},$$ 
Van der Westhuizen and Du Plessis \cite{Van1996attempt} relationship for the flow perpendicular to the arrays with random distributed parallel rods $$\frac{K}{a^{2}}=\frac{\pi \phi (1-\sqrt{1-\phi})^2}{24 (1-\phi)^{1.5}},$$
Zhu \textit{et al.}\cite{Zhu2017examination} relationship for the permeability of random fibrous porous media 
$$\frac{K}{a^{2}}=\frac{0.22-22.13 \phi + 10.85 \phi^{2} +11 \phi^{3}-21.91 (1-\phi) \ln(1-\phi)}{48 (1-\phi)^{2}}.$$

In many practical applications, porous media are fibrous networks or granular structures. The permeability of such media is very sensitive to the orientation of the constituent fibers. Alteration of fiber orientation can considerably change the permeability parameters of porous media. For example, if the fibers are mostly oriented horizontally, the permeability tends to be larger horizontally than vertically. Otherwise, if the fibers are mostly oriented in the vertical direction, the vertical permeability is higher than the horizontal permeability. Thus, fiber orientation results in directional dependence on the transport characteristics of the medium, making the porous material anisotropic in nature \cite{Xuehao2024anisotropic,Yuan2024porosity,Xu2022study,Karmakar2018squeeze,Karmakar2017note,Pramanik2026investigation}. Anisotropy is a ubiquitous feature of biological tissues and biomaterials, such as brain muscle, skin, cartilage, biogels, and tissue-engineering scaffolds, significantly influencing their mechanical and transport properties \cite{Yuan2024porosity,Naduvinamani2003effect,Savitramma2012micropolar,Wheeler1989squeeze,Karmakar2018squeeze}.

Previous studies on oscillatory squeezing flows through porous media have primarily investigated the phase lag between the squeezing force and the gap height for isotropic porous media undergoing substantial deformation, including the deformation of the solid skeleton. However, a phase lag can also arise when the solid skeleton remains essentially undeformed, while the porosity and the permeability of the porous medium evolve in response to the imposed oscillatory squeezing. Despite its relevance to weakly deformable or rigid porous structures, this case remains largely unexplored. The primary motivation of the present study is to investigate the squeezing force generated under oscillatory loading in transient squeezing flows in the presence of anisotropic porous media, where local fluid acceleration cannot be neglected. Assuming the permeability of the porous medium varies with compression while the deformation of the solid skeleton remains negligible, we obtain a numerical solution of the governing flow problem. Furthermore, for low-frequency oscillations, an asymptotic solution is obtained using the regular perturbation method. Throughout the analysis, we assume the amplitude of the plate oscillation is relatively small, consistent with the soft compression. We use these solutions to examine the phase-lag-induced force-gap hysteresis and energy dissipation due to oscillatory squeezing. The implications of these results are highlighted in the context of biological, biomechanical, tribological, and engineering applications.

\section {Mathematical formulation}\label{mathematical formulation}

\begin{figure}
\centering
{\includegraphics[height=2.2 in, width= 3.6 in]{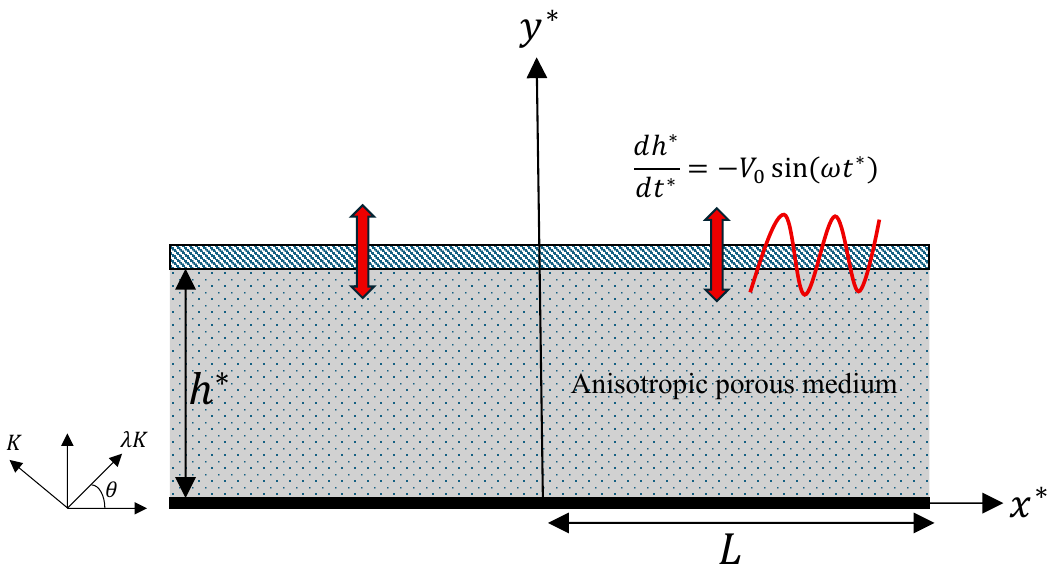}}
\caption{Schematic diagram of the physical configuration of the problem.}\label{Oscillatory squeezing geometry}
\end{figure}

The geometrical representation of the model problem is presented in Fig. \ref{Oscillatory squeezing geometry}. The model consists of an anisotropic porous medium of thickness $h^*$ confined between two parallel flat plates. The lower plate, located at $y^*=0$ is fixed, while the upper plate acting as a piston, positioned at $y^*=h^*$ undergoes an oscillatory motion. Consequently, the saturated fluid within the thin porous gap is periodically squeezed out and drawn into the porous medium. The fluid in the porous medium is assumed to be Newtonian and the porous channel has a characteristic length L, with the thin-gap condition $h^* \ll L$. The oscillatory motion of the upper plate is prescribed as $h^*=h_{0}+\frac{V_{0}}{\omega} \cos{\omega t^*}$, where $h_{0}$ denotes the mean gap height, $V_{0}$ is the characteristic velocity of the plate, $\omega$ is the angular frequency of the oscillation. The porous medium is assumed to have anisotropic permeability.

\subsection{Governing equations and boundary conditions}

The porous medium is assumed to have relatively high permeability, which permits a pronounced fluid response to the squeezing motion and justifies the inclusion of the Brinkman term. Owing to the transient nature of the flow induced by oscillatory plate motion, both the convective inertial term and the local (temporal) acceleration term are expected to be important. Accordingly, the Darcy-Lapwood-Brinkman (DLB) equation is employed to describe fluid flow within the porous medium, which is given along with the equation of continuity as follows \cite{Lang2021theoretical}

\begin{equation} \label{Governing equation}
    \frac{\partial \textbf{V}^*}{\partial t^*}+(\textbf{V}^*.\nabla) \textbf{V}^*=-\frac{1}{\rho} \nabla p^*+\frac{\mu_{e}}{\rho} \nabla^2 \textbf{V}^*-\frac{\mu}{\rho} \textbf{K}^{-1} \textbf{V}^*,
\end{equation}
\begin{equation}
    \nabla.\textbf{V}^*=0,
\end{equation}
where, $\textbf{V}^{*}=(u^{f*},v^{f*})$ is the velocity vector and $p^{*}$ is the corresponding pressure, $\rho$ is the density of the fluid, $\mu$ is the dynamic viscosity, and $\mu_{e}$ is the effective viscosity of the fluid within the porous medium.

The porous medium is assumed to be anisotropic with permeabilities $\lambda K$ and $K$ along its two principal axes. The orientation angle $\theta$ is defined as the angle between the horizontal direction and the principal axis associated with permeability $\lambda K$. Accordingly, the second order permeability tensor, $\textbf{K}$ is given by
\begin{equation}\label{Anisotropic permeability tensor}
\textbf{K}=\left(
             \begin{array}{cc}
               K (\lambda \cos^{2}{\theta}+\sin^{2}{\theta}) & K(\lambda-1)\sin{\theta} \cos{\theta} \\
               K(\lambda-1)\sin{\theta} \cos{\theta} & K (\lambda \sin^{2}{\theta}+\cos^{2}{\theta}) \\
             \end{array}
           \right).
\end{equation}

The set of governing equations will take the form
\begin{equation}
  \frac{\partial u^*}{\partial t^*} + u^* \frac{\partial u^*}{\partial x^*} + v^* \frac{\partial u^*}{\partial y^*}=-\frac{1}{\rho} \frac{\partial p^*}{\partial x^*} + \frac{\mu_{e}}{\rho} \bigg(\frac{\partial^2 u^*}{\partial x^{*2}}+\frac{\partial^2 u^*}{\partial y^{*2}}\bigg) - \frac{\mu}{\rho K} (Au^*+Bv^*),
\end{equation}
\begin{equation}
  \frac{\partial v^*}{\partial t^*} + u^* \frac{\partial v^*}{\partial x^*} + v^* \frac{\partial v^*}{\partial y^*}=-\frac{1}{\rho} \frac{\partial p^*}{\partial y^*} + \frac{\mu_{e}}{\rho} \bigg(\frac{\partial^2 v^*}{\partial x^{*2}}+\frac{\partial^2 v^*}{\partial y^{*2}}\bigg) - \frac{\mu}{\rho K} (Bu^*+Cv^*),
\end{equation}
\begin{equation}
    \frac{\partial u^*}{\partial x^*}+\frac{\partial v^*}{\partial y^*}=0.
\end{equation}
Here, $A=\sin^2{\theta}+\frac{1}{\lambda} \cos^2{\theta}$, \hspace{0.2 cm}
$B=(\frac{1}{\lambda}-1) \sin{\theta} \cos{\theta}$, \hspace{0.2 cm} and \hspace{0.2 cm}
$C=\cos^2{\theta}+\frac{1}{\lambda} \sin^2{\theta}$.

%%%%%%%%%%%%%% BOUNDARY CONDITIONS %%%%%%%%%%%%%%%%%%%%

The upper plate (piston) is moving with an oscillatory squeezing velocity. Consequently, the no-slip conditions at the surface of the piston are given by
\begin{equation}
  \text{(i)}  \quad u^*=0, \quad v^*=-V_{0} \sin{(\omega t^*)} \quad \text{at} \quad y^*=h^{*}.
\end{equation}
Fluid velocities vanish on the impermeable bottom wall and are given by
\begin{equation}
  \text{(ii)}  \quad u^*=0 \quad \text{and} \quad v^*=0 \quad \text{at} \quad y^*=0.
\end{equation}

\subsection{Non-dimensionalization of governing equations and boundary conditions}

We introduce the non-dimensional variables as
\begin{multline}
    x=\frac{x^*}{L}, \hspace{0.2 cm} y=\frac{y^*}{h^*}, \hspace{0.2 cm} u=\frac{u^*}{(V_{0}/\epsilon)}, \hspace{0.2 cm} v=\frac{v^*}{V_{0}}, \hspace{0.2 cm} p=\frac{p^*}{(\mu V_{0} L^2)/h_{0}^3}, \hspace{0.2 cm} t=\frac{t^*}{t_{0}}, \hspace{0.2 cm} t_{0}=\frac{1}{\omega}, \hspace{0.2 cm} h=\frac{h^*}{h_{0}}, \\
    M=\frac{\mu_e}{\mu}, Re=\frac{\rho V_{0} L}{\mu}, \hspace{0.2 cm} \textrm{Wo}=\sqrt{\frac{\rho \omega h^{*2}}{\mu}}, \hspace{0.2 cm} \epsilon=\frac{h^*}{L}, \hspace{0.2 cm} Da=\frac{K}{h^{*2}},
\end{multline}
where, $M$ is the viscosity ratio, $Da$ is the Darcy number, representing dimensionless permeability, $\textrm{Wo}$ is the Womersley number, representing dimensionless oscillation frequency.

We write the individual component representation of the non-dimensional form of the governing equation is given by
\begin{equation} \label{non dim eqn 1}
    \textrm{Wo}^2 \frac{\partial u}{\partial t}+\epsilon Re \bigg(u \frac{\partial u}{\partial x} + v \frac{\partial u}{\partial y}\bigg)=-h^3 \frac{\partial p}{\partial x}+M \bigg(\epsilon^2 \frac{\partial^2 u}{\partial x^2}+\frac{\partial^2 u}{\partial y^2}\bigg)-\alpha^2 (Au+\epsilon B v),
\end{equation}
\begin{equation} \label{non dim eqn 2}
    \textrm{Wo}^2 \epsilon^2 \frac{\partial v}{\partial t}+\epsilon^3 Re \bigg(u \frac{\partial v}{\partial x} + v \frac{\partial v}{\partial y}\bigg)=-h^3 \frac{\partial p}{\partial y}+M \epsilon^2 \bigg(\epsilon^2 \frac{\partial^2 v}{\partial x^2}+\frac{\partial^2 v}{\partial y^2}\bigg)-\alpha^2 \epsilon (B u-\epsilon C v),
\end{equation}
\begin{equation} \label{non dim eqn continuity}
    \frac{\partial u}{\partial x}+\frac{\partial v}{\partial y}=0,
\end{equation}
where, $\alpha^2=1/Da$ and $\epsilon=\frac{h^*}{L}\ll1$ is the aspect ratio of the porous bed. We assume that $\epsilon Re\ll1$. \\
In the leading order when $\epsilon \rightarrow 0$, Eqs. (\ref{non dim eqn 1}) and (\ref{non dim eqn 2}) reduce to the lubrication equations given by
\begin{equation} \label{Lubrication approx eqn x component}
    \textrm{Wo}^2 \frac{\partial u}{\partial t}=-h^3 \frac{\partial p}{\partial x}+M \frac{\partial^2 u}{\partial y^2}-\alpha^2 A u,
\end{equation}
\begin{equation} \label{Lubrication approx eqn y component}
    \frac{\partial p}{\partial y}=0.
\end{equation}

Non-dimensional form of the boundary conditions are given by
\begin{equation}
    \text{(i)}  \quad u=0, \quad v=\frac{d h}{d t}=-\eta \sin{t} \quad \text{at} \quad y=1,
\end{equation}
\begin{equation}
    \text{(ii)}  \quad u=0, \quad v=0 \quad \text{at} \quad y=0.
\end{equation}

The non-dimensional form of the change in gap height is given by
\begin{equation}
    h=1+\eta \cos{t}, \hspace{0.2 cm} \text{and} \hspace{0.2 cm} \eta=\frac{V_{0}}{\omega h_{0}}.
\end{equation}

We assume that porosity varies with the compression induced by the oscillating boundary. Since the porous medium is homogeneous and $h(t)$ denotes the instantaneous gap height, the porosity can be expressed as a function of gap height. Accordingly, the porosity of the porous medium at any time $t$ is given by \cite{Wu2005dynamic,Lang2019theoretical,Lang2021theoretical}
\begin{equation}
    \phi=\frac{h-(1-\phi_{0})}{h},
\end{equation}
where $\phi_{0}$ is the initial porosity of the porous medium. It is important to note that the dimensionless frequency parameter $\textrm{Wo}$ and the inverse Darcy permeability $\alpha$ vary periodically with the gap height. In particular, 
$$\alpha=\alpha_{0} h \sqrt{\frac{G(\phi_{0})}{G(\phi)}}, \quad \textrm{Wo}=\textrm{Wo}_{0} h,$$ where $\alpha_{0}$ and $\textrm{Wo}_{0}$ denote the corresponding values evaluated at the mean gap height during the oscillation cycle, i.e., $h^*=h_{0}$ ($h=1$ in non-dimensional form). Here, $\frac{K}{a^2}=G(\phi)$, a permeability-porosity correlation whose various functional forms are provided in the studies by several authors \cite{Kozeny1927ueber,Carman1937fluid,Crawford2011compression,Van1996attempt,Zhu2017examination,Lang2019theoretical,Lang2021theoretical,Jackson1963study,Jackson1986permeability} (see section \ref{Introduction}). 

In the present study, we adopt the empirical permeability-porosity relationship proposed by Zhu \textit{et al.} \cite{Zhu2017examination} for random porous media, where $$G(\phi)=\frac{0.22-22.13 \phi + 10.85 \phi^{2} +11 \phi^{3}-21.91 (1-\phi) \ln(1-\phi)}{48 (1-\phi)^{2}}.$$

To assess the sensitivity of the choice of permeability-porosity correlation, a comparative analysis based on several empirical relationships reported for random porous media is presented in the forthcoming section. In the present study, an initial porosity $\phi_{0}=0.982$ is adopted for the numerical results \cite{Lang2019theoretical}.

The periodic variation in the gap height results in a corresponding temporal variation in both $\textrm{Wo}$ and $\alpha$, while the former represents the impact of the transient inertial effect, with the latter reflecting the change in permeability arising from evolving porosity.

%$$G(\phi_0)=\frac{K_0}{a^2}, \quad G(\phi)=\frac{K}{a^2},$$ where, $a$ is the diameter of fiber of the porous material, $K_{0}$ and $K$ denote the reference and instantaneous permeability, respectively.

Differentiating Eq. (\ref{Lubrication approx eqn x component}) with respect to $y$ we get
\begin{equation}
    \textrm{Wo}^2 \frac{\partial^2 u}{\partial y \partial t}=M \frac{\partial^3 u}{\partial y^3}-\alpha^2 A \frac{\partial u}{\partial y}.
\end{equation}

We introduce a stream function of the form
\begin{equation} \label{Streamfunction form}
    \psi=-x F(y,t),
\end{equation}
where, 
\begin{equation} \label{Streamfunction defn}
    u=-\frac{\partial \psi}{\partial y} \hspace{0.5cm}  \text{and}  \hspace{0.5cm} v=\frac{\partial \psi}{\partial x}. 
\end{equation}

By substituting Eq. (\ref{Streamfunction form}) in Eq. (\ref{Lubrication approx eqn x component}), we obtain the governing equation in terms of stream function as
\begin{equation} \label{Lubrication Eqn interms of F}
    M \frac{\partial^4 F}{\partial y^4}-\textrm{Wo}^2 \frac{\partial^3 F}{\partial y^2 \partial t}-\alpha^2 A \frac{\partial^2 F}{\partial y^2}=0.
\end{equation}
The boundary conditions for the function $F(y,t)$ are
\begin{equation}
    \text{(i)} \hspace{0.2 cm} \frac{\partial F}{\partial y}=0 \hspace{0.2 cm} \text{and} \hspace{0.2 cm} F(y,t)=\eta \sin{t}, \hspace{0.2 cm} \text{at} \hspace{0.2 cm} y=1, \label{condtn 1 for F}
\end{equation}
\begin{equation}
    \text{(ii)} \hspace{0.2 cm} \frac{\partial F}{\partial y}=0 \hspace{0.2 cm} \text{and} \hspace{0.2 cm} F(y,t)=0, \hspace{0.2 cm} \text{at} \hspace{0.2 cm} y=0. \label{condtn 2 for F}
\end{equation}

Since the flow starts from a stationary state, we have 
\begin{equation} \label{Intial condition F}
F=0    \hspace{0.2 cm} \text{at} \hspace{0.2 cm} t=0.
\end{equation}

Now, from Eq. (\ref{Lubrication approx eqn x component}) we can get the pressure gradient as
\begin{equation} \label{Pressure gradient Eqn}
    h^3 \frac{\partial p}{\partial x}=x \bigg(M \frac{\partial^3 F}{\partial y^3}-\alpha^2 A \frac{\partial F}{\partial y}-\textrm{Wo}^2 \frac{\partial^2 F}{\partial t \partial y}\bigg).
\end{equation}
Integrating Eq. (\ref{Pressure gradient Eqn}) and using the condition that pressure is zero at the periphery (i.e., at $x=1$, $p=0$) we get,
\begin{equation} \label{Pressure term}
    p(x,y,t)=\frac{1}{2h^3} (1-x^2) \bigg(\textrm{Wo}^2 \frac{\partial^2 F}{\partial y \partial t}+\alpha^2 A \frac{\partial F}{\partial y}-M \frac{\partial^3 F}{\partial y^3}\bigg).
\end{equation}

The net vertical force (per unit width) exerted on the bearing by the fluid inside the gap is given by
\begin{equation}\label{Non dimensional force}
\mathcal{F^*}=-2 \int_{0}^{L} \left. \sigma_{yy} \right|_{y=1} dx^*=-2 \int_{0}^{L} \left. \left(-p^{*}+2 \mu \frac{\partial v^{*}}{\partial y^*}\right) \right|_{y=1} dx^*.
\end{equation}
This is the force generated during the lubrication mechanism and acts to resist the motion of the bearing during both the squeezing and the separation phases of the oscillatory motion. Hence, the oscillatory squeezing force applied at the surface of the bearing given in Eq. (\ref{Non dimensional force}) can be written in non-dimensional form when $\epsilon \rightarrow 0$ as
\begin{equation}
F_{sq}= 2 \int_{0}^{1} \left. p(x,y,t)\right|_{y=1} d x.
\end{equation}

The oscillatory squeezing force is given by
\begin{equation}\label{Force term}
   F_{sq} = \left. \frac{2}{3 h^3} \bigg(\textrm{Wo}^2 \frac{\partial^2 F}{\partial y \partial t}+\alpha^2 A \frac{\partial F}{\partial y}-M \frac{\partial^3 F}{\partial y^3}\bigg)\right|_{y=1}.
\end{equation}

\section{Result and discussion} \label{results and discussions}

It may be noted that $\textrm{Wo} \equiv \textrm{Wo} (h(t))$ and $\alpha \equiv \alpha (h(t))$, which makes Eq. (\ref{Lubrication Eqn interms of F}) less tractable analytically. Eq. (\ref{Lubrication Eqn interms of F}) is a fourth-order linear parabolic PDE in the spatial variable $y \in [0,1]$ and time $t \ge 0$ with a time-dependent coefficient $\textrm{Wo(t)}$ and $\alpha(t)$. We solve Eqs. (\ref{Lubrication Eqn interms of F})-(\ref{Intial condition F}) using a Method of Lines (MOL), where the spatial domain is discretized using a finite difference method on a uniform grid, converting the PDEs into a system of ODEs in time. During oscillatory squeezing, both oscillation frequency $\textrm{Wo}$ and the inverse permeability parameter $\alpha$ vary periodically with gap height and therefore depend on the instantaneous plate movement.

To characterize their effects, we present the results in terms of the reference values $\textrm{Wo}_{0}$ and $\alpha_0$, which are evaluated at the average gap height over an oscillation cycle. For the prescribed initial values of $\textrm{Wo}_{0}$ and $\alpha_{0}$, the corresponding transient values of $\textrm{Wo}$ and $\alpha$ can be determined for each time step. The emerging non-dimensional parameters are $\textrm{Wo}_{0}$, $\alpha_0$, $\eta$, $M$, $\theta$, and $\lambda$. Therefore, subsequent discussions will be concerned with the effects of $\textrm{Wo}_{0}$, $\alpha_0$, $\eta$, $M$, $\theta$ and $\lambda$ on the flow field.

%%%%%%%%%%%%%%%%%%%%%%%%%%%%%%%%%%%%%%%%%%%%%%%%%%%%%%%%%%%%%%%%%%%%%%%%%%%%%%%%%%%%%%%%%%%%%%%%%

\subsection{Evolution of pressure distribution}

\begin{figure}
\begin{center}
{\includegraphics[height=3.5 in, width=4.0 in]{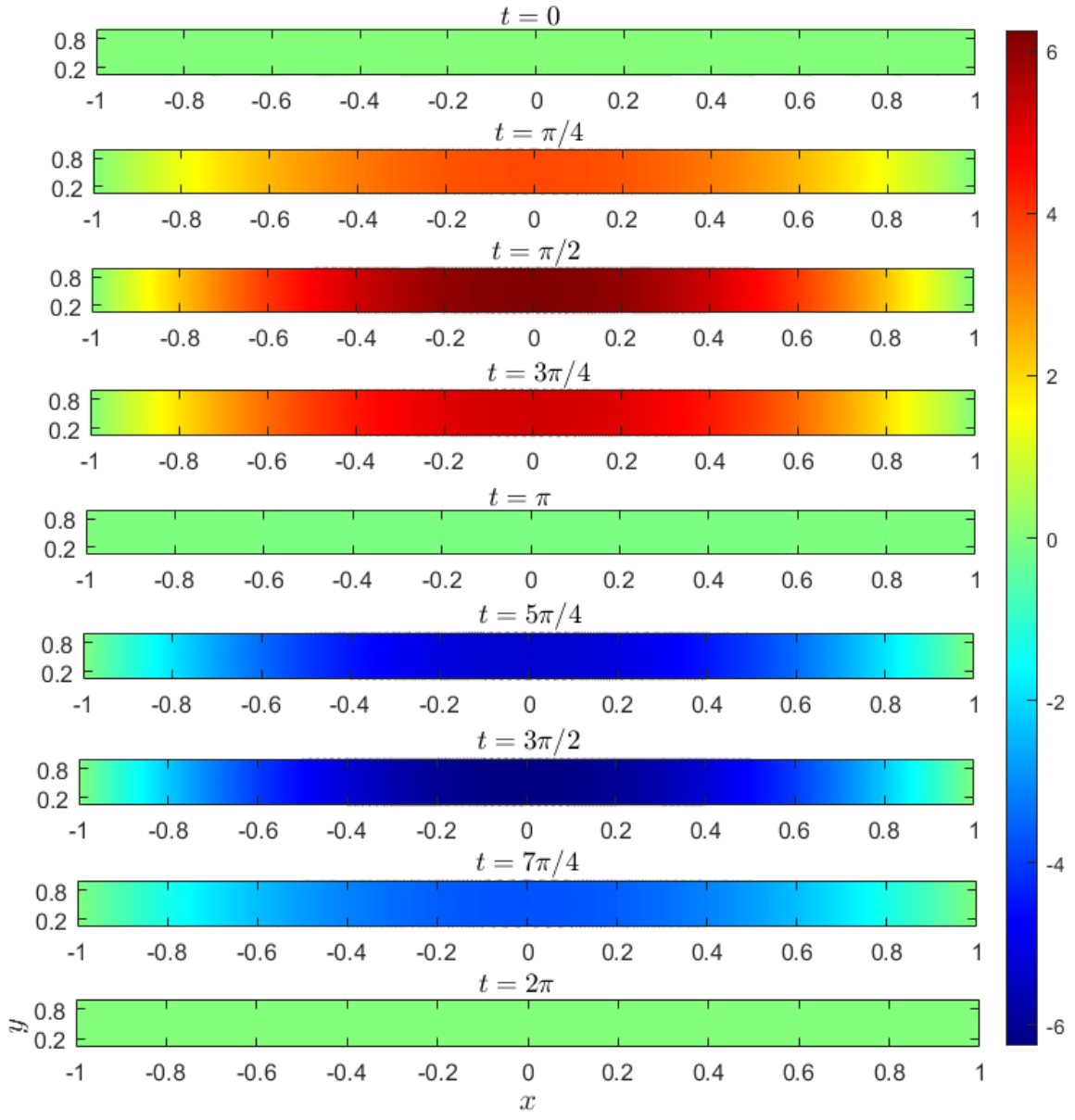}}\hspace{0.1 in}
\caption{Pressure distribution in different time instances when $\textrm{Wo}_{0}=1$, $\eta=0.1$, $\alpha_{0}=10$, $\lambda=1$, $\theta=0$, $M=1$.}\label{Pressure density diff t}
\end{center}
\end{figure}

Figure \ref{Pressure density diff t} shows the pressure distribution and its evolution with time over one full oscillation cycle. The pressure field is essentially determined by the oscillatory motion of the upper plate, whose position and velocity are given by $h(t)=1+\eta \cos{t}$, and $\frac{d h}{d t}=-\eta \sin{t}$, respectively. The pressure distribution at different time instants provide useful information about the development and progression inside the gap. The pressure profile can be used to identify phases of the oscillation cycle with strong or weak pressure gradients, providing a more detailed picture of the underlying flow dynamics. Based on the sign and magnitude of the upper wall velocity, one full cycle can be divided into four distinct phases. In phase I ($0\leq t\leq \pi/2$), the upper plate starts from rest, and accelerates downward, reaching its maximum downward (negative) velocity `$\eta$' at $t=\pi/2$. The confined fluid within the porous medium is squeezed strongly at this instant, providing the pick pressure of the cycle.  In phase II ($\pi/2\leq t\leq\pi$), the upper plate continues moving downward but decelerates, with its velocity falling to zero at $t=\pi$ where gap reaches minimum width. The rate of compression correspondingly weakens through this phase, and hence the corresponding pressure relaxes, reaching a local minimum at $t=\pi$, where the upper wall is momentarily stationary at its lowest position. In the phase III ($\pi\leq t\leq3\pi/2$), the upper wall reverses its direction and accelerates upward, reaching its maximum upward (positive) velocity $\eta$ at $t=3 \pi/2$. During this phase, decompression begins, causing the gap height to increase; correspondingly, the pressure decreases and reaches its minimum at $t=3 \pi/2$. Finally, in Phase IV, ($3\pi/2\leq t\leq2\pi$) the upper wall decelerates, and returns to its starting position, and the pressure relaxes back toward the initial state, completing one cycle of oscillation.

%%%%%%%%%%%%%%%%%%%%%%%%%%%%%%%%%%%%%%%%%%%%%%%%%%%%%%%%%%%%%%%%%%%%%%%%%%%%%%%%%%%%%%%%%%%%%%%%%%%%%%%%%%

\subsection{Streamlines for different phases}

\begin{figure}
    \centering
    \subfigure[$t=\frac{\pi}{2}$]{\label{Streamline phase1}\includegraphics[height=1.4 in, width=2.2 in]{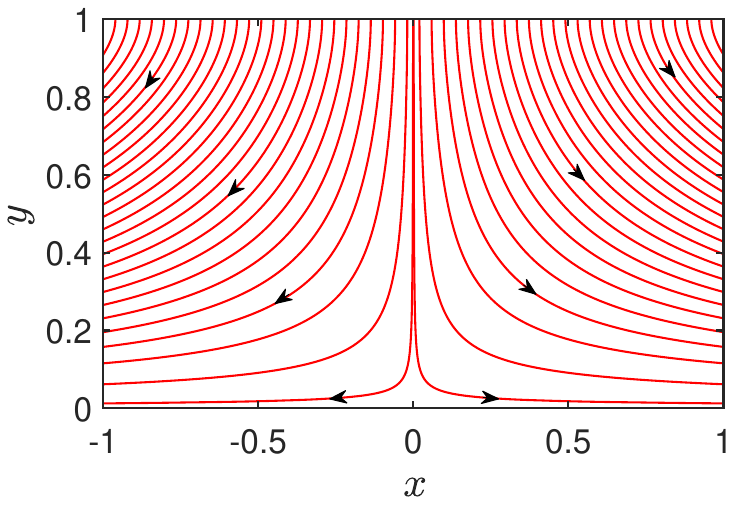}}
    \subfigure[$t=\pi$]{\label{Streamline phase2}\includegraphics[height=1.4 in, width=2.2 in]{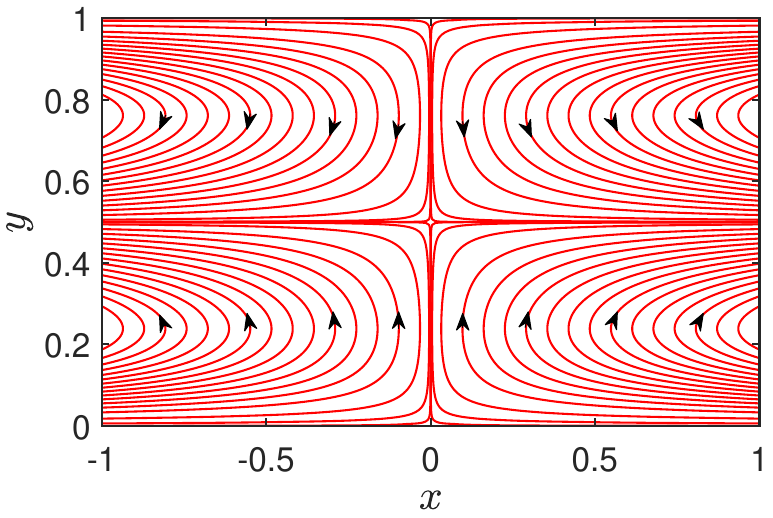}}
    \subfigure[$t=\frac{3\pi}{2}$]{\label{Streamline phase3}\includegraphics[height=1.4 in, width=2.2 in]{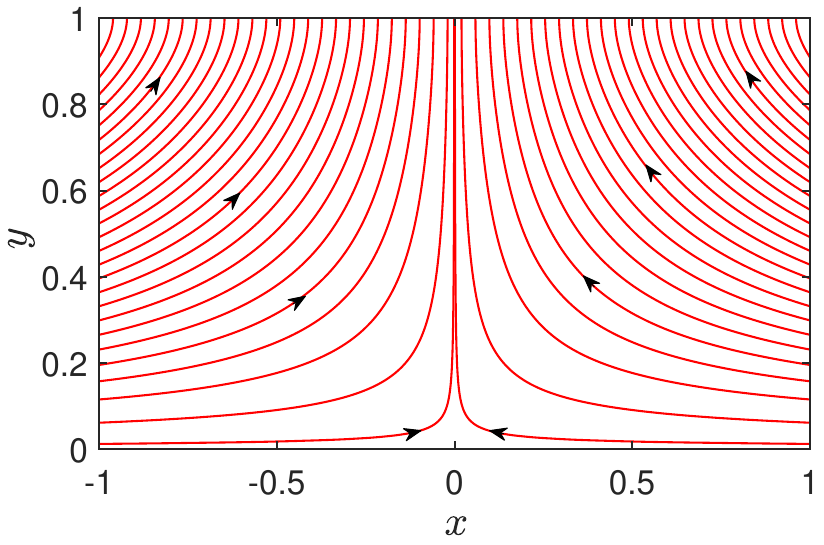}}
    \subfigure[$t=2 \pi$]{\label{Streamline phase4}\includegraphics[height=1.4 in, width=2.2 in]{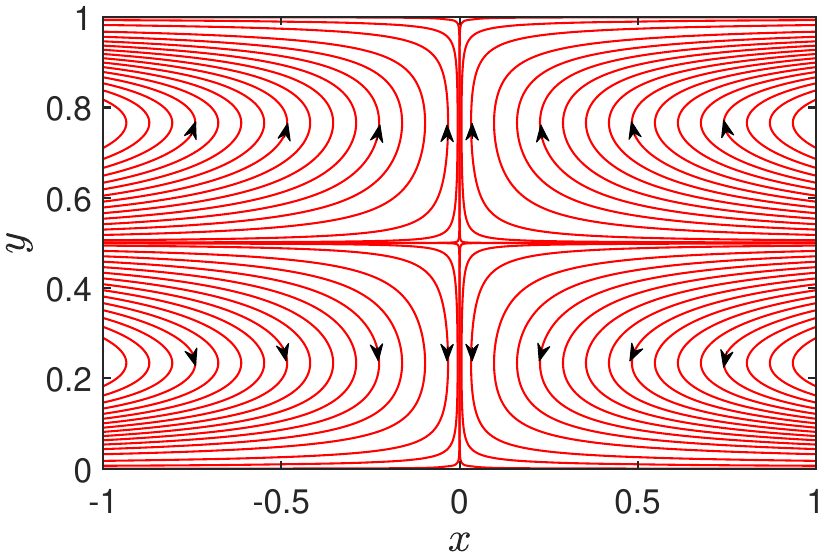}}
    \caption{Streamlines at different transient time when $\eta=0.1$, $\textrm{Wo}_{0}=1$, $M=1$, $\alpha_{0}=10$, $\lambda=1$, $\theta=0$.}
    \label{Streamlines for diff phase}
\end{figure}

In this section, we study the flow behavior at different time instances of one oscillation cycle of the upper plate. Figure \ref{Streamlines for diff phase} presents a sequence of computed streamlines, illustrating how the flow evolves within one complete oscillation cycle. The flow undergoes periodic reversal in response to the bearing's compression and decompression, changing direction during each complete oscillation cycle. The streamlines are symmetric about $x=0$, reflecting the symmetric nature of the imposed wall motion on the flow field. In figure \ref{Streamlines for diff phase}, we present the streamlines at four different phase-transition points i.e., at $t=\pi/2$, $t=\pi$, $t=3 \pi/2$ and $2 \pi$, respectively. 
The bearing (upper piston) starts from rest and drives the flow as it oscillates over time. Figure \ref{Streamline phase1} shows the streamline at the first transition point $t=\pi/2$. The  downward squeezing velocity of the upper plate attains its maximum magnitude at $t=\pi/2$. Correspondingly, the pressure generated by the squeezing motion reaches its maximum at this instant. The pressure buildup is more pronounced in the central region than near the periphery, creating a pressure gradient that drives the fluid from the central region toward the peripheral region. Upon reaching the bottom wall ($y=0$), the flow turns sharply toward the peripheral region, with the corresponding streamlines becoming nearly parallel to x-axis. This behavior arises from the impermeable, no-penetration condition at the lower plate, which forces the normal component of the velocity to vanish and distorts the fluid entirely into the horizontal direction. 
As the system approaches the second transition point $t=\pi$, the downward motion of the piston decelerates and eventually stops. At this instant, the fluid velocity may become negative near the upper boundary while remaining positive in the central  region, indicating the coexistence  of outward and inward fluid motion. In this case, fluid is entrained from the lateral region to fill the low-pressure area near the centerline (see figures. \ref{Pressure density diff t} and \ref{Streamline phase2}). At the third transition point $t=3 \pi/2$, the upward acceleration of the piston causes the gap to expand, leading to a releases of pressure built up within the fluid. At this instants the pressure in the central  region becomes lower  than the periphery region, creating a pressure gradient that  draws the fluid inward (see figure. \ref{Streamline phase3}). 
Finally, at the fourth transition point, i.e., at $t=2 \pi$, the piston moves back to original position with an upward decelerating motion. Contrary to the streamline pattern observed in the second transition phase ($t=\pi$), the fluid in this phase (i.e., $t= 2 \pi$) is displaced from the central region and expelled towards the walls along the mid plane, eventually distorting almost parallel to the $x$-axis due to the impermeable nature of both plates (see figure \ref{Streamline phase4}).

\subsection{Velocity-height phase portraits} \label{Velocity height phase portraits}

\begin{figure}
    \centering
    \subfigure[]{\label{u vs ht for alpha0 0}\includegraphics[height=2.0 in, width=2.0 in]{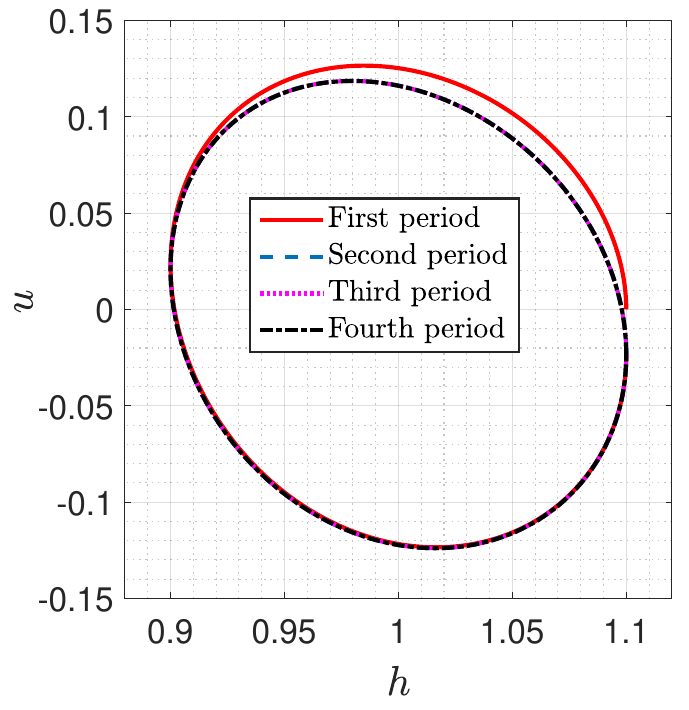}}
    \subfigure[]{\label{u vs ht for alpha0 10}\includegraphics[height=2.0 in, width=2.0 in]{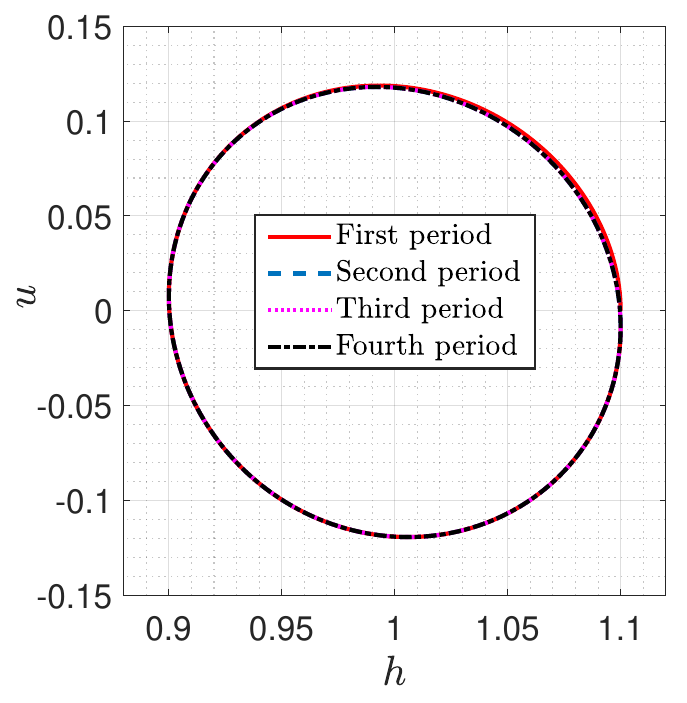}}
    \caption{Velocity-height phase portrait when (a) $\alpha_{0}=0$ (clear flow situation) and (b) $\alpha_{0}=10$ (presence of porous medium) for the parameters $\textrm{Wo}_{0}=10$, $\lambda=1$, $\theta=0$, $\eta=0.1$, $M=1$.}
    \label{u vs ht diff alpha0}
\end{figure}

So far we discussed the oscillatory squeezing flow field for the first period of oscillation. However, we would like to observe the flow field when the piston completes multiple periods of oscillation. In view of this, we have plotted the velocity-height phase portrait in figure \ref{u vs ht diff alpha0}, where the horizontal velocity  component $u$ is plotted against the gap height $h$. We show the phase portrait upto four complete periods of oscillation. Figure \ref{u vs ht for alpha0 0} shows the corresponding velocity-height phase portrait when $\alpha_0=0$, i.e., for the corresponding clear flow situations (in the absence of a porous medium), while figure \ref{u vs ht for alpha0 10} represents the same where $\alpha_0=10$ (in the presence of porous medium). We see that for the first period of oscillation (red solid line), the trajectory in ($h,u$) space traces a spiral. The spiraling behavior reflects the transient response of the flow field during the initial time, which has not yet adjusted to the imposed periodic oscillation of the piston. By the second period (dashed blue line), the trajectory has essentially converge onto a repeating closed orbit, and the trajectory in the third period (dotted magenta) and fourth period (dash-dotted black) almost overlaps with the trajectory of the second period. Thus, the second, third, and fourth periods follow nearly similar trajectories and converge into a single closed loop, indicating that the flow evolves toward a self-repeating time-periodic stable state (limit cycle). We observe that the transient flow field approaches a time-periodic steady state more rapidly when the gap is filled with a porous medium (figure \ref{u vs ht for alpha0 10}) than in the corresponding pure fluid case (figure \ref{u vs ht for alpha0 0}). This indicates that the presence of the porous medium accelerates the decay of the transient effects and stabilizes the flow field.

%The relationship between velocity and height for different oscillation periods for clear-flow and porous-medium conditions is shown in Fig. \ref{u vs ht diff alpha0}. When $\alpha_{0}=0$, the porous resistance disappears, indicating almost clear-flow situations. As seen in Fig. \ref{u vs ht for alpha0 0}, a noticeable variation is evident between the velocity-height loops of the first and second periods. Conversely, when \(\alpha_{0}=10\), indicating the presence of porous medium, the loops demonstrate a significantly lower fluctuation between successive periods (Fig. \ref{u vs ht for alpha0 10}).
%This behavior may result from the additional resistance offered by the porous medium, which damps the transient part of the fluid motion and allows the velocity field to adjust more rapidly to the imposed oscillatory forcing. As a result, the system reaches its periodic steady state faster when the porous medium is present. Following around the second interval, the velocity-height response exhibits a nearly periodic nature, with the differences between consecutive cycles becoming minimal. The findings indicate that the porous medium accelerates the dissipation of the first transient reaction, enabling the system to reach its stable oscillatory state more rapidly than in the clear-flow scenario.

\begin{figure}
    \centering
    \subfigure[$\lambda=0.5$]{\label{u vs h lambda pt5}\includegraphics[height=1.6 in, width=1.6 in]{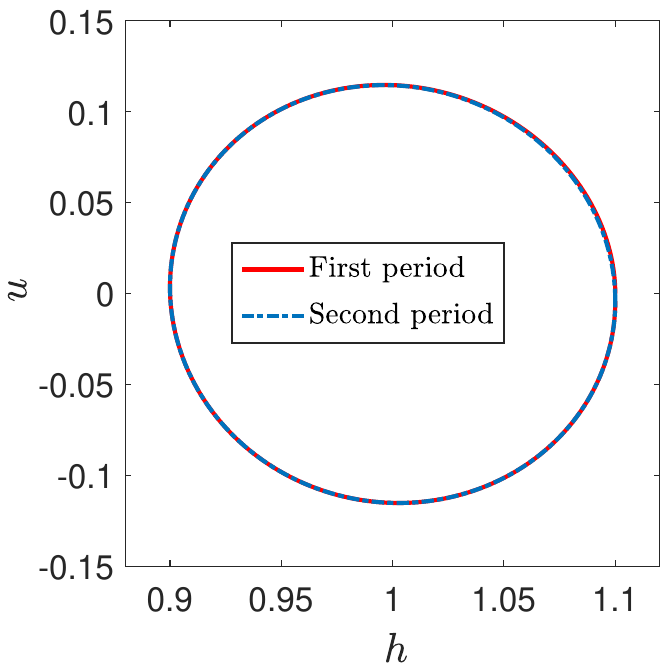}}
    \subfigure[$\lambda=1$]{\label{u vs h lambda 1}\includegraphics[height=1.6 in, width=1.6 in]{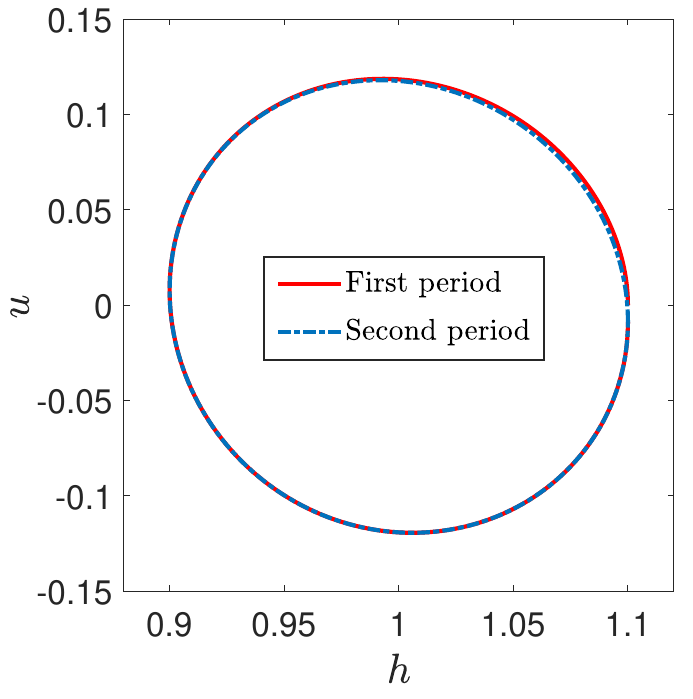}}
    \subfigure[$\lambda=2$]{\label{u vs h lambda 2}\includegraphics[height=1.6 in, width=1.6 in]{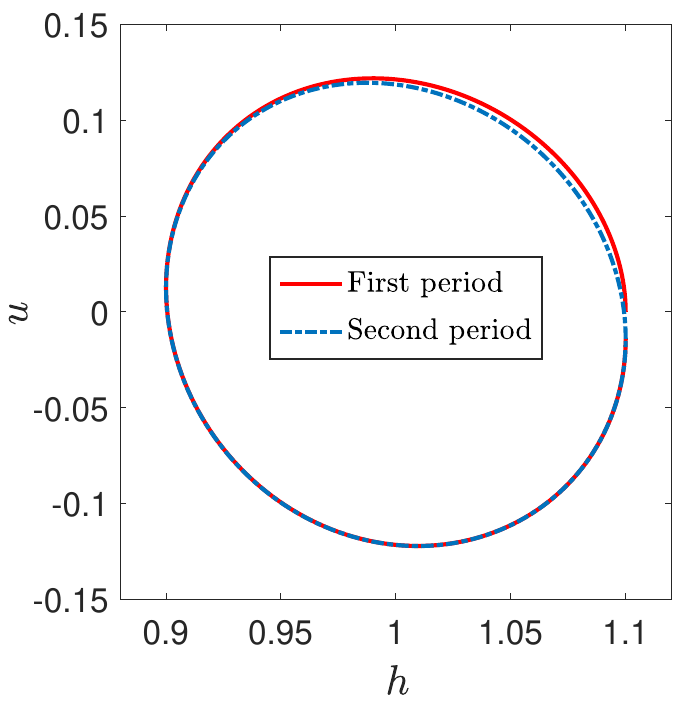}}
    \caption{Velocity-height phase portrait and effect of anisotropic permeability ratio ($\lambda$) when the parameter values are $\textrm{Wo}_{0}=10$, $\alpha_{0}=10$, $\theta=0$, $\eta=0.1$, $M=1$.}
    \label{u vs ht diff lambda}
\end{figure}

To investigate the influence of the anisotropic permeability ratio on the stability of the flow field, we plot $u$-$h$ phase portrait in figure \ref{u vs ht diff lambda}, for different values of $\lambda$. Figures \ref{u vs h lambda pt5}-\ref{u vs h lambda 2} present the velocity-height phase portraits for $\lambda=0.5,1$ and $2$, respectively. It is evident that increasing $\lambda$ delays the convergence of the flow field to its time-periodic stable state. This is attributed to the enhanced horizontal permeability with increasing $\lambda$, which leads to a higher horizontal seepage velocity. The resulting enhancement of transient response prolongs the time required for the flow field to attain a time-periodic stable state.

%%%%%%%%%%%%%%%%%%%%%%%%%%%%%%%%%%%%%%%%%%%%%%%%%%%%%%%%%%%%%%%%%%%%%%%%%%%%%%%%%%%%%%%%%%%

%\begin{figure}
 %   \centering
 %   \subfigure[]{\label{u vs ht for eta pt1}\includegraphics[height=2.0 in, width=2.0 in]{u_vs_h_at_diff_period_eta_pt1.pdf}}
%    \subfigure[]{\label{u vs ht for eta pt5}\includegraphics[height=2.0 in, width=2.0 in]{u_vs_h_at_diff_period_eta_pt5.pdf}}
 %   \caption{Velocity-height relationship when (a) $\eta=0.1$ and (b) $\eta=0.5$ for the parameters $\textrm{Wo}_{0}=10$, $\lambda=1$, $\theta=0$, $\alpha_{0}=10$, $M=1$ (at $x=1$ and $y=0.5$).}
 %   \label{u vs ht diff eta}
%\end{figure}

%%%%%%%%%%%%%%%%%%%%%%%%%%%%%%%%%%%%%%%%%%%%%%%%%%%%%%%%%%%%%%%%%%%%%%%%%%%%%%%%%%%%%%%%%%%%

To assess convergence of the flow field towards a self repeating stable state, we compute the root mean square relative difference between two consecutive cycles, denoted by $\Delta u_{rms}$ and defined by

\begin{equation} \label{u RMS formula}
    \Delta u_{rms}=\frac{\sqrt{\frac{1}{m} \sum_{j=1}^{m} \big(u_{N}(t_{j})-u_{N-1}(t_{j})\big)^2}}{\textrm{max}_{N,j}|u_{N}(t_{j})|},
\end{equation}
where, $m$ represents the number of points (time-discretization) in each cycle, $N$ is the total number of oscillation cycles. Since the fluid is driven by oscillatory motion of the upper piston, the flow response evolves from an initial transient state toward a periodic, self-repeating stable state. As $\Delta u_{rms} \rightarrow 0 $ with increasing number of oscillation cycles $N$, the flow field is said to have reached the periodic stable state.

\begin{figure}
    \centering
    \subfigure[For different $\alpha_{0}$]{\label{u RMS diff alpha}\includegraphics[height=2.1 in, width=2.2 in]{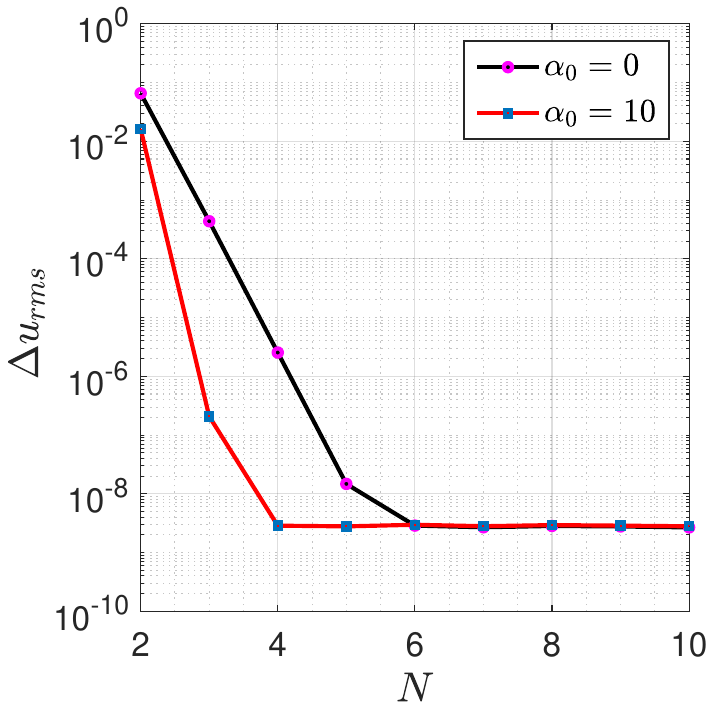}}
    \subfigure[For different $\lambda$]{\label{u RMS diff lambda}\includegraphics[height=2.1 in, width=2.2 in]{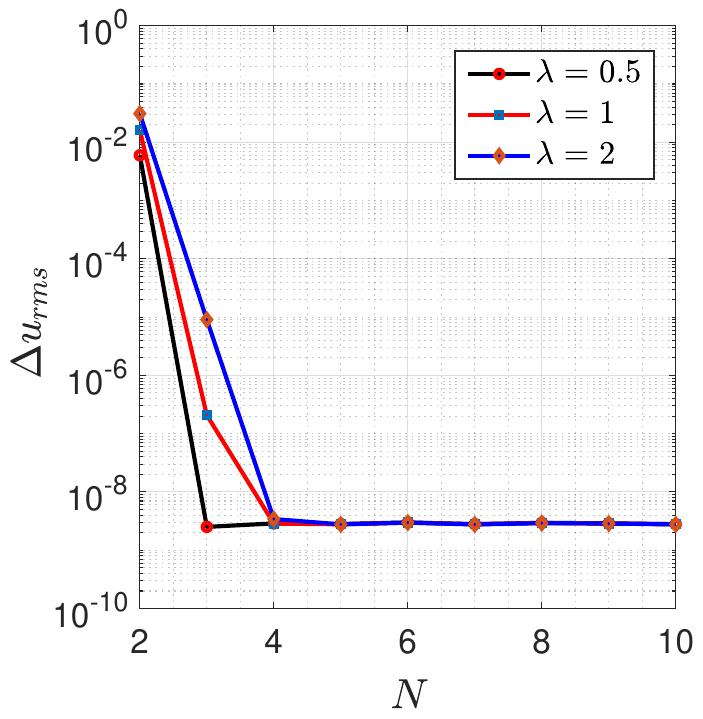}}
    \caption{The change in $\Delta u_{rms}$ with number of cycles ($N$).}
    \label{u RMS diff alpha and lambda}
\end{figure}

Figure \ref{u RMS diff alpha and lambda} shows the convergence behavior for different permeability parameters ($\alpha_0$) and anisotropic ratios ($\lambda$). Figure \ref{u RMS diff alpha} shows two cases, the clear flow ($\alpha_0=0$) and the flow in the presence of a porous medium ($\alpha_0=10$). The result shows that the system reaches the periodic stable state more rapidly when a porous medium is present. In the clear flow situation, a periodic stable state is achieved at $N \ge 6$, however, in the presence of a porous medium, it occurs at $N \ge 4$. Figure  \ref{u RMS diff lambda} presents the corresponding convergence analysis for different $\lambda$. When vertical permeability dominates over horizontal permeability (i.e., $\lambda=0.5$), the convergence to the periodic stable state occurs faster (at $N \ge 3$) compared to $\lambda=1,2$ (see figures \ref{u vs ht diff alpha0} - \ref{u vs ht diff lambda}).

\subsection{Velocity distribution across the porous layer}

During oscillatory squeezing, periodic compression and decompression of the piston can produce a flow configuration in which outward and inward fluid motion coexist within the porous layer. A representative instance occurs at the second transition point $t=\pi$, where inertial effects are significant for $\textrm{Wo}_0=10$. In all the cases considered, the fluid in the core region moves outward ($u>0$); while in a thin region near the wall the fluid exhibits inward motion ($u<0$). This negative counter flow occurs as a consequence of the continuity constraint and associated pressure field.

\begin{figure}
    \centering
    \subfigure[]{\label{u vs y diff M plot}\includegraphics[height=1.8 in, width=2.2 in]{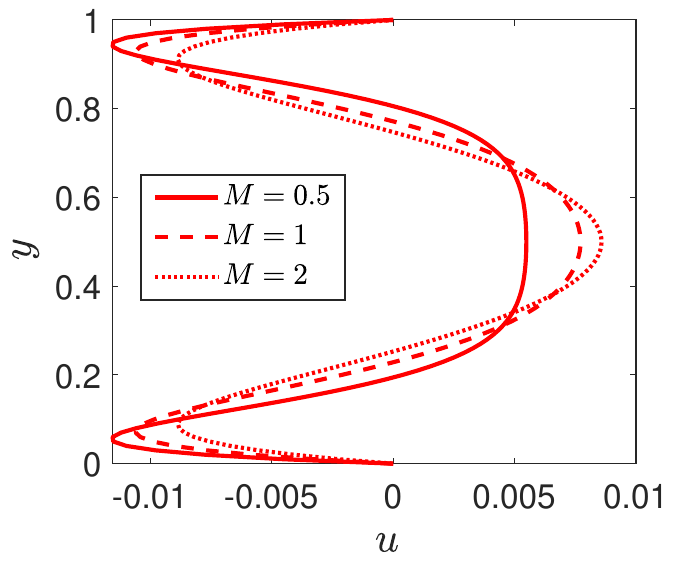}}
    \subfigure[]{\label{v vs y diff M plot}\includegraphics[height=1.8 in, width=2.2 in]{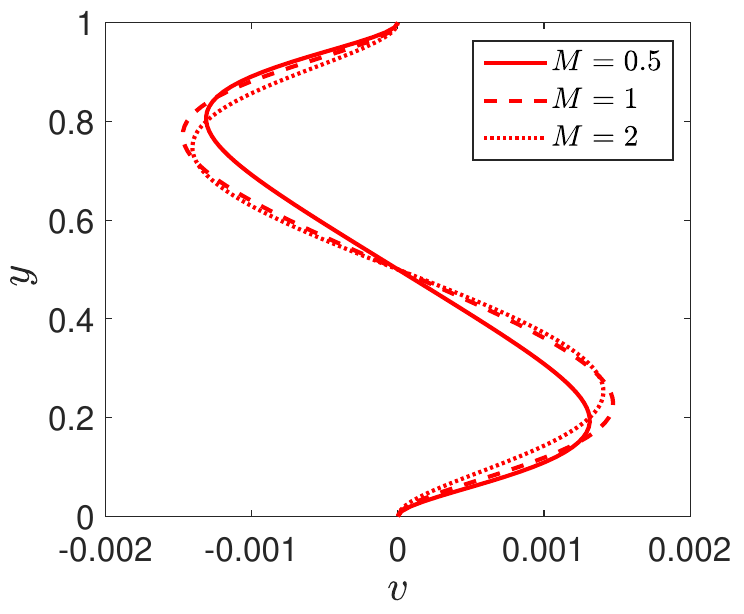}}
    \caption{Velocity distribution for different viscosity ratio ($M$) at $t=\pi$ when the parameter values are $\eta=0.1$, $\textrm{Wo}_{0}=10$, $\alpha_{0}=10$, $\lambda=1$, $\theta=0$.}
    \label{u and v vs y diff M}
\end{figure}

Figures \ref{u vs y diff M plot}-\ref{v vs y diff M plot} show the horizontal and vertical velocity profiles, respectively, for different values of the viscosity ratio, $M$. As $M$ increases, the magnitude of the horizontal velocity in the core region increases, while the associated boundary layer becomes progressively thicker due to the enhanced viscous diffusion resulting from the increased effective viscosity of the porous medium (figure \ref{u vs y diff M plot}). A similar trend is seen for the vertical velocity (see figure \ref{v vs y diff M plot}) with increasing $M$, the peak of `$v$' moves toward the mid plane from the wall, consistent with a thicker boundary layer.

\begin{figure}
    \centering
    \subfigure[]{\label{u vs y diff theta plot}\includegraphics[height=1.8 in, width=2.2 in]{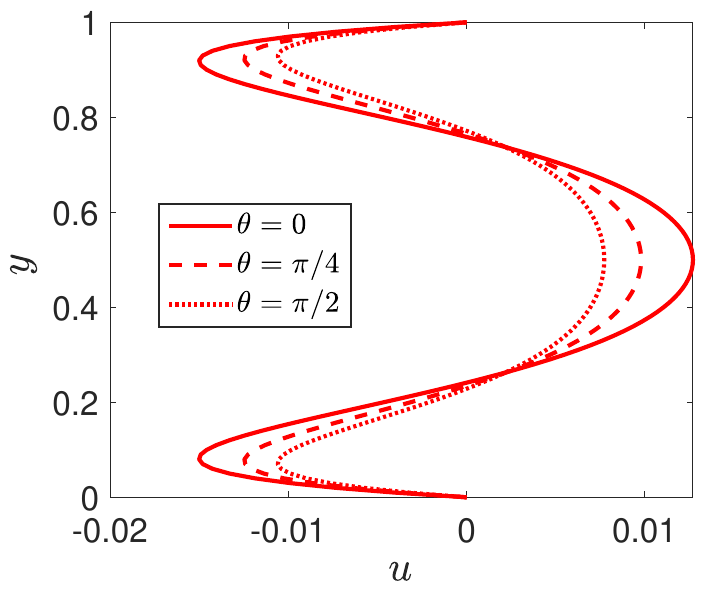}}
    \subfigure[]{\label{v vs y diff theta plot}\includegraphics[height=1.8 in, width=2.2 in]{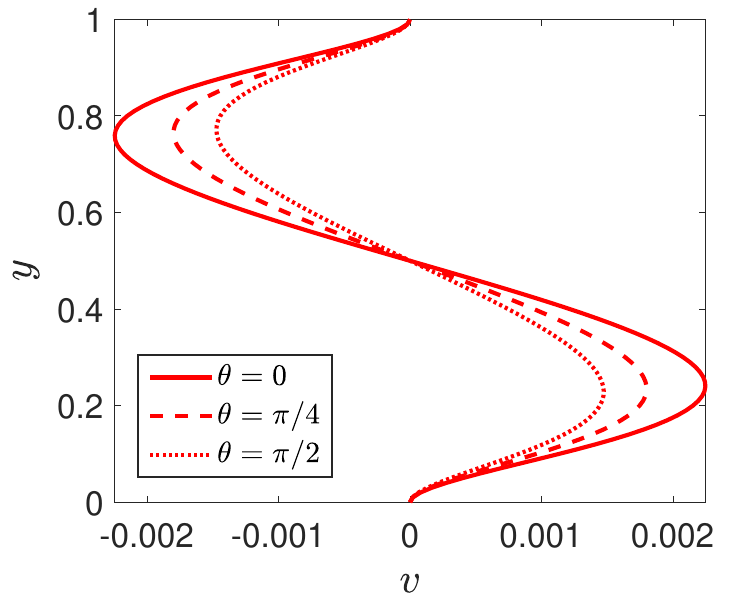}}
    \caption{Velocity distribution for different anisotropic angle ($\theta$) at $t=\pi$ when the parameter values are $\eta=0.1$, $\textrm{Wo}_{0}=10$, $\alpha_{0}=10$, $\lambda=2$, $M=1$.}
    \label{u and v vs y diff theta}
\end{figure}

Figure \ref{u and v vs y diff theta} illustrates the corresponding velocity distribution for different anisotropic angles $\theta$. As $\theta$ increases, the magnitude of both horizontal and vertical velocity decreases. When $\theta=0$ and $\lambda=2$, the permeability in the horizontal direction is relatively higher, which facilitates the fluid flow in the horizontal direction (see figure \ref{u vs y diff theta plot}). On the other hand, increasing $\theta$ changes the permeability direction experienced by the flow. The fluctuations in vertical velocity also decrease with increasing $\theta$, indicating a weaker unsteady response of the flow (see figure \ref{v vs y diff theta plot}).

\begin{figure}
    \centering
    \subfigure[]{\label{u vs y diff lambda plot}\includegraphics[height=1.8 in, width=2.2 in]{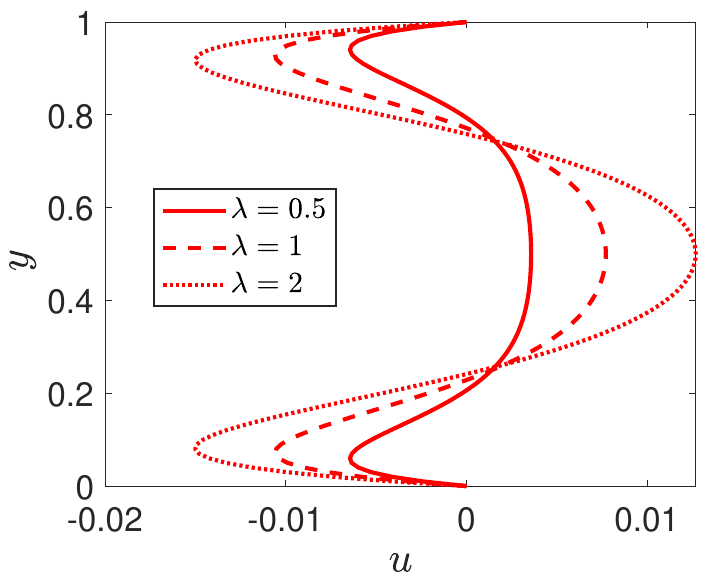}}
    \subfigure[]{\label{v vs y diff lambda plot}\includegraphics[height=1.8 in, width=2.2 in]{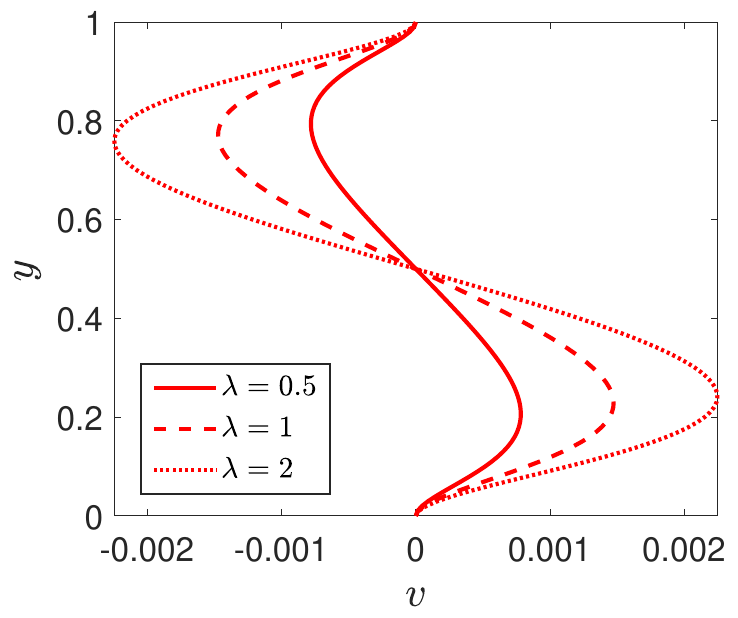}}
    \caption{Velocity distribution for different anisotropic permeability ratio ($\lambda$) at $t=\pi$ when the parameter values are $\eta=0.1$, $\textrm{Wo}_{0}=10$, $\alpha_{0}=10$, $\theta=0$, $M=1$.}
    \label{u and v vs y diff lambda}
\end{figure}

Figure \ref{u and v vs y diff lambda} shows the corresponding velocity distribution for different anisotropic ratios, $\lambda$. As $\lambda$ increases, the magnitude of the horizontal velocity in the core region increases due to enhanced permeability in the horizontal direction (see figure \ref{u vs y diff lambda plot}). However, the magnitude of the horizontal velocity ($u$) is larger than the transverse velocity ($v$), indicating that the flow is predominantly oriented in the horizontal direction. We see that the velocity fluctuations become more pronounced with increasing $\lambda$, indicating a stronger response of the flow to the oscillatory squeezing motion (see figures. \ref{u vs y diff lambda plot}-\ref{v vs y diff lambda plot}). In addition, the boundary layer becomes thicker as $\lambda$ increases, as the velocity is significantly influenced by the motion of the wall (see figure \ref{u vs y diff lambda plot}).

%%%%%%%%%%%%%%%%%%%%%%%%%%%%%%%%%%%%%%%%%%%%%%%%%%%%%%%%%%%%%%%%%%%%%%%%%%%%%%%%%%%%%%%%%%%%%%%%%
%%%%%%%%%%%%%%%%%%%%%%%%%%%%%%%%%%%%%%%%%%%%%%%%%%%%%%%%%%%%%%%%%%%%%%%%%%%%%%%%%%%%%%%%%%%

\subsection{Response to low oscillating frequency loading} \label{Perturbation solution}

When the squeezing depth $\eta\ll 1$, the amplitude of the gap-height oscillation is small relative to the mean gap, so the compression of the fluid domain and consequently the temporal variation of $\textrm{Wo}$ and $\alpha$ through their dependence on $h(t)$ is negligible over an oscillation cycle. Under this assumption, $\textrm{Wo}$ and $\alpha$ can be treated as approximately constant and evaluated at the mean (average) gap height $h_{0}$. Accordingly, throughout this section, the results are presented in terms of $\textrm{Wo}_{0}$ and $\alpha_{0}$, computed at an average gap height rather than their instantaneous gap height-dependent counterparts $\textrm{Wo}(t)$ and $\alpha(t)$.  

When $\textrm{Wo}_{0} \ll 1$, the oscillation frequency is low enough that $\textrm{Wo}_{0}^{2}$ can be treated as a small perturbation parameter. This allows us to expand $F(y,t)$ as a regular perturbation expansion in $\textrm{Wo}_{0}^{2}$ as 
\begin{equation} 
    F=F_{0}+\textrm{Wo}_{0}^2 F_{1}+\textrm{Wo}_{0}^4 F_{2}+O(\textrm{Wo}_{0}^6).
    \label{Perturbation expansion}
\end{equation}
Substituting Eq. (\ref{Perturbation expansion}) in the original Eq. (\ref{Lubrication approx eqn x component}) we will solve the problem up to $O(\textrm{Wo}_{0}^4)$.

The leading order equation is
\begin{equation} \label{Leading order pertrb eqn F0}
    M \frac{\partial^4 F_{0}}{\partial y^4}-\alpha^2 A \frac{\partial^2 F_{0}}{\partial y^2}=0.
\end{equation}

The leading order boundary conditions are
\begin{equation}
    \text{(i)} \hspace{0.2 cm} \frac{\partial F_{0}}{\partial y}=0 \hspace{0.2 cm} \text{and} \hspace{0.2 cm} F_{0}(y,t)=\eta \sin{t}, \hspace{0.2 cm} \text{at} \hspace{0.2 cm} y=1, \label{condtn 1 for F0}
\end{equation}
\begin{equation}
    \text{(ii)} \hspace{0.2 cm} \frac{\partial F_{0}}{\partial y}=0 \hspace{0.2 cm} \text{and} \hspace{0.2 cm} F_{0}(y,t)=0, \hspace{0.2 cm} \text{at} \hspace{0.2 cm} y=0. \label{condtn 2 for F0}
\end{equation}

Since, Eq. (\ref{Leading order pertrb eqn F0}) does not contains derivative w.r.t. $t$, to solve the leading order problem we consider 
\begin{equation} \label{Soltn of F0 by f0}
    F_{0}(y,t)=f_{0}(y) \sin{t}.
\end{equation}
Therefore, from Eq.(\ref{Leading order pertrb eqn F0}) we get
\begin{equation} \label{Eqn for f0}
    M \frac{d^4 f_{0}}{d y^4}-\alpha^2 A \frac{d^2 f_{0}}{d y^2}=0,
\end{equation}
and the corresponding boundary conditions are
\begin{equation}
    \text{(i)} \hspace{0.2 cm} \frac{d f_{0}}{d y}=0 \hspace{0.2 cm} \text{and} \hspace{0.2 cm} f_{0}=\eta, \hspace{0.2 cm} \text{at} \hspace{0.2 cm} y=1, \label{condtn 1 for f0}
\end{equation}
\begin{equation}
    \text{(ii)} \hspace{0.2 cm} \frac{d f_{0}}{d y}=0 \hspace{0.2 cm} \text{and} \hspace{0.2 cm} f_{0}=0, \hspace{0.2 cm} \text{at} \hspace{0.2 cm} y=0. \label{condtn 2 for f0}
\end{equation}

The solution for Eq. (\ref{Eqn for f0}) is presented as
\begin{equation}
    f_{0}(y)=C_{1} \cosh{(\xi y)}+C_{2} \sinh{(\xi y)}+C_{3} y+C_{4},
\end{equation}
where, $\xi= \sqrt{\frac{\alpha^2 A}{ M}}$ and $C_{1}$, $C_{2}$, $C_{3}$, $C_{4}$ are arbitrary constants and using the boundary conditions presented in Eqs. (\ref{condtn 1 for f0}-\ref{condtn 2 for f0}) we can get the values of the constant presented below

\begin{multline*}
    C_{1}=\frac{\eta (\cosh{\xi}-1)}{2-2 \cosh{\xi}+\xi \sinh{\xi}}, \quad C_{2}=-\frac{\eta \sinh{\xi}}{2-2 \cosh{\xi}+\xi \sinh{\xi}}, \quad C_{3}=\frac{\eta \xi \sinh{\xi}}{2-2 \cosh{\xi}+\xi \sinh{\xi}},\\
C_{4}=-\frac{\eta (\cosh{\xi}-1)}{2-2 \cosh{\xi}+\xi \sinh{\xi}}.
\end{multline*}

The $O(\textrm{Wo}_{0}^2)$ equation is
\begin{equation} \label{order of Wo2 pertrb eqn F1}
    M \frac{\partial^4 F_{1}}{\partial y^4}-\alpha^2 A \frac{\partial^2 F_{1}}{\partial y^2}-\frac{\partial^3 F_{0}}{\partial y^2 \partial t}=0.
\end{equation}

The $O(\textrm{Wo}_{0}^2)$ boundary conditions are
\begin{equation}
    \text{(i)} \hspace{0.2 cm} \frac{\partial F_{1}}{\partial y}=0 \hspace{0.2 cm} \text{and} \hspace{0.2 cm} F_{1}(y,t)=0, \hspace{0.2 cm} \text{at} \hspace{0.2 cm} y=1, \label{condtn 1 for F1}
\end{equation}
\begin{equation}
    \text{(ii)} \hspace{0.2 cm} \frac{\partial F_{1}}{\partial y}=0 \hspace{0.2 cm} \text{and} \hspace{0.2 cm} F_{1}(y,t)=0, \hspace{0.2 cm} \text{at} \hspace{0.2 cm} y=0. \label{condtn 2 for F1}
\end{equation}
We consider the solution for the $O(\textrm{Wo}_{0}^2)$ problem as
\begin{equation}
    F_{1}(y,t)=f_{1}(y) \cos{t}
\end{equation}
Therefore, solving Eq. (\ref{order of Wo2 pertrb eqn F1}) we get,
\begin{equation}
    f_{1}(y)=D_{1}+D_{2} y+D_{3} \cosh{(\xi y)}+D_{4} \sinh{(\xi y)}+\frac{y}{2 \xi M} \bigg(C_{1} \sinh{(\xi y)}+C_{2} \cosh{(\xi y)}\bigg),
\end{equation}
where, $D_{1}$, $D_{2}$, $D_{3}$ and $D_{4}$ are arbitrary constants and can solve using the boundary conditions presented in Eqs. (\ref{condtn 1 for F1}-\ref{condtn 2 for F1}) which are given by

$$D_{1}=\frac{\xi C_{2}+\sinh{\xi}\bigg(C_{2}(\xi^2-\cosh{\xi}+1)-C_{1} \sinh{\xi}\bigg)+\xi \cosh{\xi}(C_{1} \xi-C_{2})}{2M\xi^2(\xi \sinh{\xi}-2 \cosh{\xi}+2)},$$
$$D_{2}=\frac{\sinh{\xi}\bigg(C_{2} \sinh{\xi}+C_{1} \cosh{\xi-\xi C_{2}-C_{1}}\bigg)+C_{1} \xi \big(1-\xi \cosh{\xi}\big)}{2M\xi(\xi \sinh{\xi}-2 \cosh{\xi}+2)},$$
$$D_{3}=\frac{-\xi C_{2}+\sinh{\xi}\bigg(C_{1} \sinh{\xi}-C_{2} \xi^2+C_{2} \cosh{\xi}-C_{2}\bigg)-\xi \cosh{\xi}(C_{1} \xi-C_{2})}{2M\xi^2(\xi \sinh{\xi}-2 \cosh{\xi}+2)},$$
$$D_{4}=\frac{(\sinh{\xi}-\xi) C_{1}+\cosh{\xi}\bigg(C_{1} \xi-C_{1} \sinh{\xi}+2 C_{2}\bigg)-C_{2}(1+\cosh^2{\xi})}{2M\xi^2(\xi \sinh{\xi}-2 \cosh{\xi}+2)}.$$

The $O(\textrm{Wo}_{0}^4)$ equation is
\begin{equation} \label{order of Wo4 pertrb eqn F2}
    M \frac{\partial^4 F_{2}}{\partial y^4}-\alpha^2 A \frac{\partial^2 F_{2}}{\partial y^2}-\frac{\partial^3 F_{1}}{\partial y^2 \partial t}=0.
\end{equation}

The $O(\textrm{Wo}_{0}^4)$ boundary conditions are
\begin{equation}
    \text{(i)} \hspace{0.2 cm} \frac{\partial F_{2}}{\partial y}=0 \hspace{0.2 cm} \text{and} \hspace{0.2 cm} F_{2}(y,t)=0, \hspace{0.2 cm} \text{at} \hspace{0.2 cm} y=1, \label{condtn 1 for F2}
\end{equation}
\begin{equation}
    \text{(ii)} \hspace{0.2 cm} \frac{\partial F_{2}}{\partial y}=0 \hspace{0.2 cm} \text{and} \hspace{0.2 cm} F_{2}(y,t)=0, \hspace{0.2 cm} \text{at} \hspace{0.2 cm} y=0. \label{condtn 2 for F2}
\end{equation}
We consider the solution for the $O(\textrm{Wo}_{0}^4)$ problem as
\begin{equation}
    F_{2}(y,t)=f_{2}(y) \sin{t}.
\end{equation}
Therefore, solving Eq. (\ref{order of Wo4 pertrb eqn F2}) we get,
\begin{multline}
     f_{2}(y)=E_{1}+E_{2} y+E_{3} \cosh{(\xi y)}+E_{4} \sinh{(\xi y)}-\frac{y}{2 \xi M} \bigg(D_{3} \sinh{(\xi y)}+D_{4} \cosh{(\xi y)}\bigg) \\
    -\frac{1}{2 M^2 \xi^2}\bigg(\big(\frac{y^2}{4}+\frac{2}{\xi^2}\big) \big(C_{1} \cosh{(\xi y)}+C_{2} \sinh{(\xi y})\big)-\frac{y}{4 \xi} \big(C_{1} \sinh{(\xi y)}+C_{2} \cosh{(\xi y)}\big)\bigg),
\end{multline}

where, $E_{1}$, $E_{2}$, $E_{3}$ and $E_{4}$ are arbitrary constants and can solve using the boundary conditions presented in Eqs. (\ref{condtn 1 for F2}-\ref{condtn 2 for F2}). The values of the constants are not presented due to it's complicated form.

%The force presented in Eq. (\ref{Force term}) upto $O(\textrm{Wo}^4)$ term is given as

%\begin{equation} \label{Perturbation Force}
%    F_{sq} = \frac{2}{3 h^3} \bigg[\frac{A}{Da} \frac{\partial F_{0}}{\partial y}-M \frac{\partial^3 F_{0}}{\partial y^3}+\textrm{Wo}^2 \bigg(\frac{\partial^2 F_{0}}{\partial y \partial t}+\frac{A}{Da} \frac{\partial F_{1}}{\partial y}-M \frac{\partial^3 F_{1}}{\partial y^3}\bigg)+\textrm{Wo}^4 \bigg(\frac{\partial^2 F_{1}}{\partial y \partial t}+\frac{A}{Da} \frac{\partial F_{2}}{\partial y}-M \frac{\partial^3 F_{2}}{\partial y^3}\bigg)\bigg].
%\end{equation}

%Now, substituting the values of $F_{0}$, $F_{1}$ and $F_{2}$ in Eq. (\ref{Perturbation Force}) we get,
%\begin{multline}
%    F_{sq}=\frac{2}{3 h^3} \bigg[\bigg(\bigg(\frac{A}{Da} \frac{d f_{0}}{d y}-M \frac{d^3 f_{0}}{d y^3}\bigg)+\textrm{Wo}^4 \bigg(\frac{A}{Da} \frac{d f_{2}}{d y}-\frac{d f_{1}}{d y}-M \frac{d^3 f_{2}}{d y^3}\bigg)\bigg) \sin{t} \\
%    +\textrm{Wo}^2 \bigg(\frac{d f_{0}}{d y}+\frac{A}{Da} \frac{d f_{1}}{d y}-M \frac{d^3 f_{1}}{d y^3}\bigg) \cos{t}\bigg].
%\end{multline}

When the oscillation amplitude $\eta \ll 1$, then $1/h^{3} \approx 1- 3 \eta \cos(t)+O(\eta^{2})$. Correspondingly, force term presented in Eq. (\ref{Force term}) will take the form given below
\begin{equation}\label{Force parametric form}
    F_{sq}=\big(X \sin{t}+Y \cos{t}\big) (1-3 \eta \cos{t}),
\end{equation}
where, 
\begin{equation}
   X=\left.\frac{2}{3} \bigg[\bigg(\alpha^2 A \frac{d f_{0}}{d y}-M \frac{d^3 f_{0}}{d y^3}\bigg)+\textrm{Wo}_{0}^4 \bigg(\alpha^2 A \frac{d f_{2}}{d y}-\frac{d f_{1}}{d y}-M \frac{d^3 f_{2}}{d y^3}\bigg)\bigg]\right|_{y=1},
\end{equation}
and
\begin{equation}
    Y=\left.\frac{2}{3}\textrm{Wo}_{0}^2 \bigg(\frac{d f_{0}}{d y}+\alpha^2 A \frac{d f_{1}}{d y}-M \frac{d^3 f_{1}}{d y^3}\bigg)\right|_{y=1}.
\end{equation}

Therefore, Eq. (\ref{Force parametric form}) can be presented as
\begin{equation} \label{Force parametric form 2}
    F_{sq}=R \sin{(t+\Theta)} (1-3 \eta \cos{t}),
\end{equation}
where, $R=\sqrt{X^2+Y^2}$ \hspace{0.2 cm} and \hspace{0.2 cm} $\Theta=\tan^{-1}(\frac{Y}{X})$.

\subsubsection{Piriform-shaped force-gap hysteresis} \label{Teardrop subsection}

Due to the oscillatory movement, the height of the impermeable bearing at any time instance is given by $$h=1+\eta \cos{t},$$ and the corresponding squeezing force by  $$F_{sq}=R \sin{(t+\Theta)} (1-3 \eta \cos{t}).$$ Here, $\Theta$ is the phase lag that measures deviation from a purely viscous reference state to a transient inertial state.  On eliminating the parameter $t$, the algebraic curve takes the form 
\begin{equation}\label{teardrop-curve}
\frac{\left(\frac{F_{sq}}{R (4-3h)}- \frac{h-1}{\eta} \sin(\Theta)\right)^{2} }{\cos^2(\Theta)} +\frac{(h-1)^2}{\eta^2}=1. 
\end{equation}
Eq. (\ref{teardrop-curve}) represents a special form of piriform curve or peg-top curve. 

One may note that when the inertial transient force is absent, i.e., $\textrm{Wo}_{0}=0$, then $\Theta=0$, and the algebraic curve takes the form 
\begin{equation}
    \frac{F_{sq}^2}{X_{0}^2 (4-3h)^2}+\frac{(h-1)^2}{\eta^2}=1.
\end{equation}
where,
\begin{equation}
    X_{0}= \left.\frac{2}{3} \bigg(\alpha^2 A \frac{d f_{0}}{d y}-M \frac{d^3 f_{0}}{d y^3}\bigg)\right|_{y=1}.
\end{equation}
We can see that replacing `$F_{sq}$' by `$-F_{sq}$' leaves the loop unchanged, indicating the loop is symmetric about the $h$-axis. When $\textrm{Wo}\neq 0$, there is a phase lag, $\Theta$, the symmetry of the piriform-shaped curve is lost, and it becomes tilted.

The formation of force-gap hysteresis clearly indicates energy dissipation per complete cycle, which equals the area of the closed loop, defined by 
\begin{equation} \label{Area of loop}
 \mathcal{A}=\left|\oint F_{sq} dh\right|=\left|\int_{0}^{2\pi} F_{sq}(t) h'(t) dt\right|.  
\end{equation}

When oscillating amplitude $\eta \ll 1$ and oscillating frequency $\textrm{Wo}_{0} \ll 1$, then the approximate area of the loop is
\begin{equation}
 \mathcal{A}=\left|\pi \eta R \cos(\Theta)\right|.   
\end{equation}
The area of the loop formed in the $F_{sq}$-$h$ space quantifies the energy dissipated per cycle, as phase lag causes the force during the squeezing stroke ($h$ decreasing) to differ from that during the opening stroke ($h$ increasing). In any fixed $h$, there are two moments per cycle when the gap takes the value, one while squeezing and one while opening. These two moments are 
\begin{equation}
t_{1}=\arccos{\left(\frac{h-1}{\eta}\right)}, \quad \textrm{and} \quad t_{2}= 2 \pi-t_{1}.    
\end{equation}
Define $\Delta F_{sq}=F_{sq}(t_{1})-F_{sq}(t_{2})$, which is the difference in the force the porous medium exerts at the same gap height $h$, depending on whether it is being compressed or released. The width of the loop at any height is given by 
\begin{equation}
\Delta F_{sq}=2 R \cos(\Theta) \sqrt{1-\left(\frac{h-1}{\eta}\right)^2}  (1- 3 (h-1)).   
\end{equation}

%%%%%%%%%%%%%%%%%%%%%%%%%%%%%%%%%%%%%%%%%%%%%%%%%%%%%%%%%%%%%%%%%%%%%%%%%%%%%%%%%%%%%%%%%%%%%%%%%%%%

\subsection{Effect of oscillatory parameters on pressure and squeezing force}

\begin{figure}
    \centering
    \subfigure[]{\label{Fsq h diff cycle alpha0 0 eta pt1}\includegraphics[height=1.4 in, width=2.0 in]{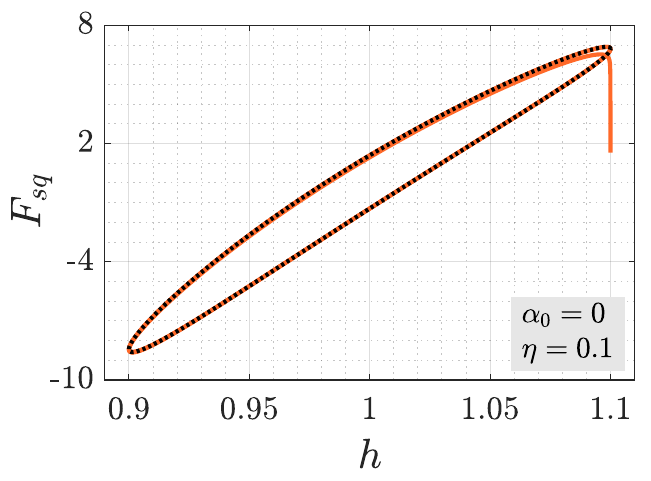}}
    \subfigure[]{\label{Fsq h diff cycle alpha0 0 eta pt5}\includegraphics[height=1.4 in, width=2.0 in]{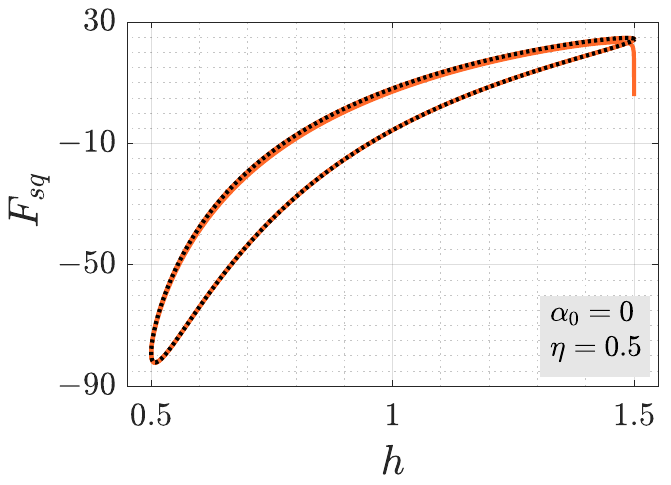}}
    \subfigure[]{\label{Fsq h diff cycle alpha0 10 eta pt1}\includegraphics[height=1.4 in, width=2.0 in]{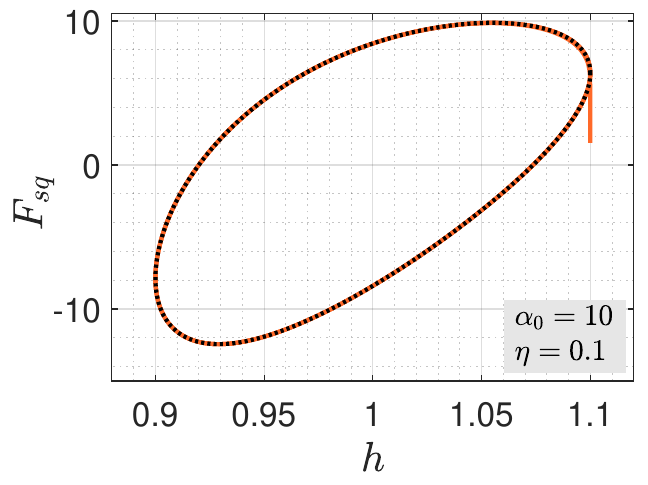}}
    \subfigure[]{\label{Fsq h diff cycle alpha0 10 eta pt5}\includegraphics[height=1.4 in, width=2.0 in]{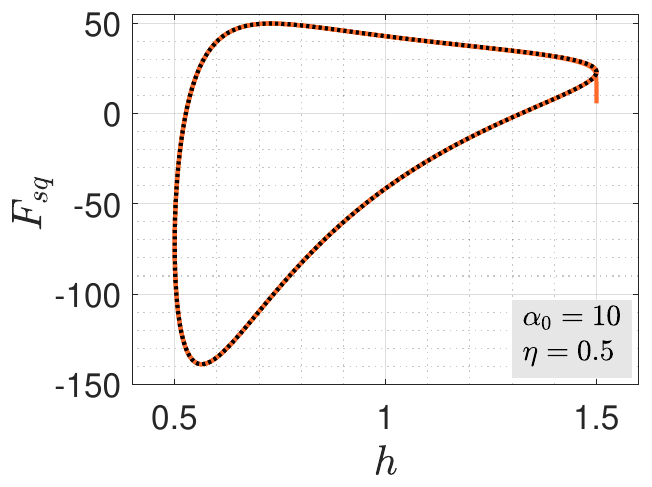}}
    \caption{Force-height phase portrait for the parameters $M=1$, $\textrm{Wo}_{0}=10$, $\lambda=1$, $\theta=0$. The phase portrait spans four complete oscillation cycles. The orange solid curves represent the first three consecutive cycles, while the black dotted curve represents the fourth cycle.}
    \label{Force vs ht diff cycle}
\end{figure}

As discussed in section \ref{Velocity height phase portraits}, the flow field reaches a self-repeating periodic stable state after completing several cycles of piston oscillation, as evidenced by the velocity-height phase plane trajectory. A similar behavior can be observed from the force-height ($F_{sq}$-$h$) trajectory presented in figure \ref{Force vs ht diff cycle}. The trajectory in the $F_{sq}$-$h$ plane initially exhibits a spiral-like pattern, which reflects the transient response of the flow field before it adjusts to the imposed periodic oscillation of the piston. As the number of oscillation cycles increases, the spiral approaches a closed self-repeating trajectory, indicating the attainment of a periodic state. Figures \ref{Fsq h diff cycle alpha0 0 eta pt1}-\ref{Fsq h diff cycle alpha0 0 eta pt5} show the $F_{sq}$-$h$ trajectories when the gap is filled with pure fluid ($\alpha_0=0$), whereas figures \ref{Fsq h diff cycle alpha0 10 eta pt1}-\ref{Fsq h diff cycle alpha0 10 eta pt5} show the corresponding trajectories when the gap is saturated with a porous medium ($\alpha_0=10$), for low and high oscillation amplitude, $\eta$. A clear distinction is observed between the porous medium and the clear-fluid cases. Particularly, the size of the force-height loop is larger in the presence of a porous medium, indicating a stronger dissipative response due to the additional resistance imposed by the porous medium. On the other hand, the clear fluid case exhibits a larger spiral tail, implying that the transient response persists for a longer duration before the trajectory converges to a periodic stable state. Sometimes trajectories of this type are referred to as hysteresis loops (see e.g., Fiori et al. \cite{Fiori2023flow}). For a relatively larger oscillation amplitude ($\eta=0.5$), the $F_{sq}$-$h$ trajectory deviates from an elliptical shape and develops a tilted piriform shape hysteresis loop (see figure \ref{Force vs ht diff cycle}). This deviation arises from the enhanced variation of the instantaneous gap and the nonlinear dependence of squeezing pressure on the gap (i.e, $p\sim {1/h(t)^3}$).

%\textcolor{blue}{Another observation from this study indicates that for high oscillation amplitude ($\eta=0.5$), the $F_{sq}$-$h$ trajectory deforms significantly, causing the hysteresis loop to lose symmetry around its axis (see Fig. \ref{Force vs ht diff cycle}). The enhanced fluctuation of the gap and the resulting nonlinear flow response increases the phase lag between the force and the instantaneous gap, resulting in a more asymmetric hysteresis loop}.

%%%%%%%%%%%%%%%%%%%%%%%%%%%%%%%%%%%%%%%%%%%%%%%%%%%%%%%%%%%%%%%%%%%%%%%%%%%%%%%%%%%%%%%%%%%%%%%%%%%%%%%%%%%%%%%%%%%%%%
%%%%%%%%%%%%%%%%%%%%%%%%%%%%%%%%%%%%%%%%%%%%%%%%%%%%%%%%%%%%%%%%%%%%%%%%%%%%%%%%%%%%%%%%%%%%%%%%%%%%%%%%%%%%%%%%%%%%%%%%

\begin{figure}
    \centering
    \subfigure[$\textrm{Wo}_{0} \le 1$]{\label{Pressure vs t diff Low Wo}\includegraphics[height=1.7 in, width=1.9 in]{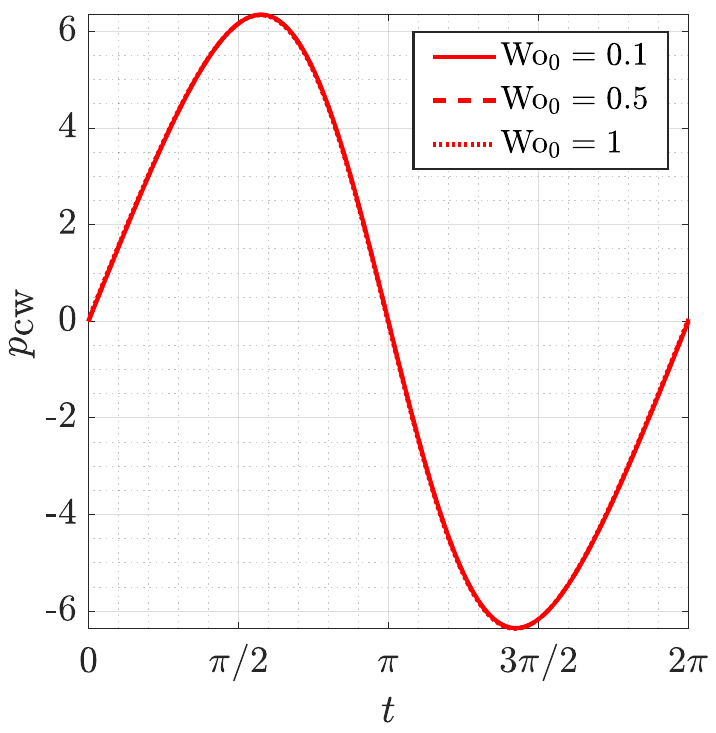}}
    \subfigure[$\textrm{Wo}_{0} >1 $]{\label{Pressure vs t diff High Wo}\includegraphics[height=1.71 in, width=1.9 in]{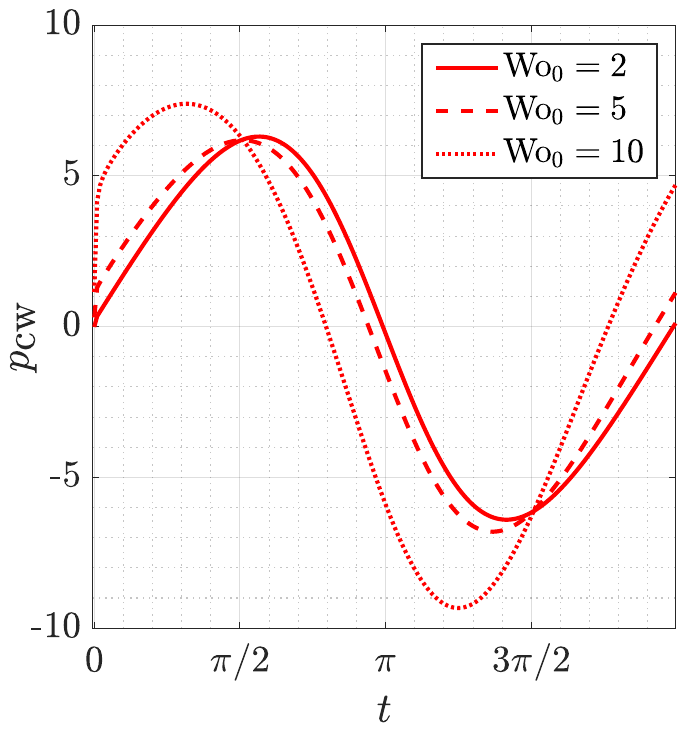}}
    \subfigure[$\textrm{Wo}_{0} \le 1$]{\label{Force vs ht diff Wo less eq 1}\includegraphics[height=1.8 in, width=2.0 in]{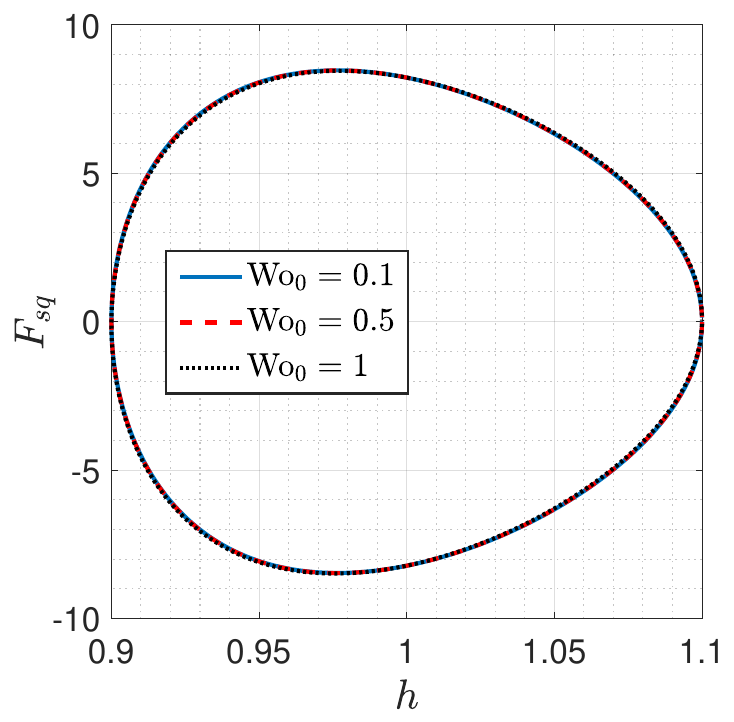}}
    \subfigure[$\textrm{Wo}_{0} >1 $]{\label{Force vs ht diff Wo grtr than 1}\includegraphics[height=1.8 in, width=2.0 in]{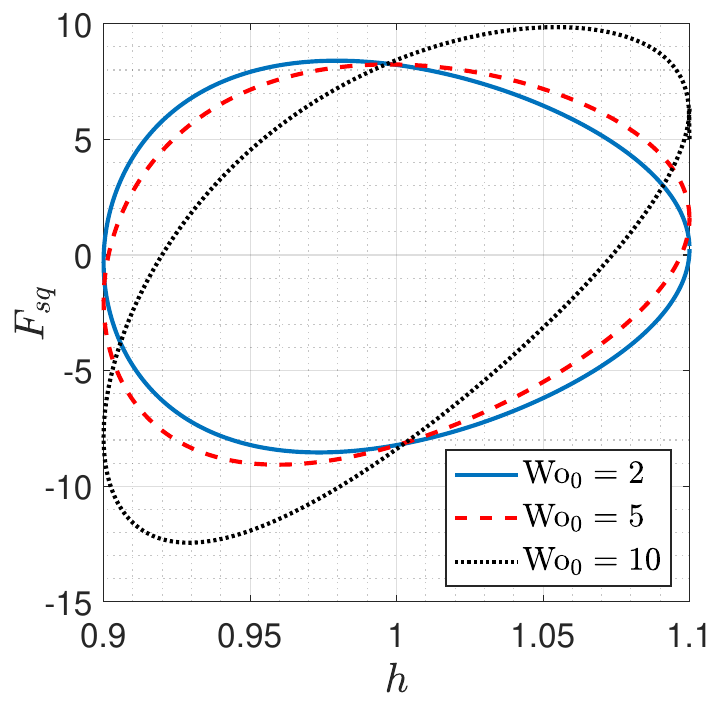}}
    \caption{(a,b) Temporal pressure distribution and (c,d) Force-height ($F_{sq}$-$h$) phase portraits for different oscillatory frequency ($\textrm{Wo}_{0}$) when $\lambda=1$, $\theta=0$, $\alpha_{0}=10$, $\eta=0.1$, $M=1$.}
    \label{Pressure vs t and Force vs ht diff Wo}
\end{figure}

Since we previously observed that transient inertial effects are more pronounced during the first oscillation period, in this section we analyze the corresponding flow field over the first complete oscillation cycle, i.e., $t \in [0,2 \pi]$. To visualize the effect of inertia during the first period of oscillation, we evaluate the central pressure $p_{\textrm{cw}}$ on the piston from Eq. (\ref{Pressure term}) at $x=0$ and $y=1$. Figures \ref{Pressure vs t diff Low Wo}-\ref{Pressure vs t diff High Wo} show the temporal variation of the pressure response, in which figure \ref{Pressure vs t diff Low Wo} shows it for low Womersley numbers and figure \ref{Pressure vs t diff High Wo} shows it for high Womersley numbers. In figure \ref{Pressure vs t diff Low Wo}, we see that all three curves merge into a single indistinguishable sinusoidal curve, with the dashed line ($\textrm{Wo}_0=0.5$) and the dotted line ($\textrm{Wo}_0=1$) completely overlapping with the solid line ($\textrm{Wo}_0=0.1$). The pressure response follows a sinusoidal pattern, completing the cycle exactly in phase with the wall velocity $\frac{dh}{dt}=-\eta \sin{t}$. The nearly perfect overlapping of all three pressure curves indicates that for $\textrm{Wo}_0 \le 1$, the flow is effectively a quasi-steady regime where the impact of unsteady inertial effect is negligible compared to viscous diffusion. In this regime, the fluid responds essentially to the wall motion. On the other hand, figure \ref{Pressure vs t diff High Wo} clearly demonstrates the influence of Womersley number on both the amplitude and phase of the pressure response. As $\textrm{Wo}_0$ increases from $2$ to $10$, the amplitude of the central pressure, $p_{\textrm{cw}}$ increases. In addition to this, an increase in pressure amplitude results in a pronounced phase shift to the wall velocity, particularly for higher values of $\textrm{Wo}_0$. This phase-shift behavior indicates the increasing dominance of transient inertial effects over viscous diffusion at higher Womersley numbers. 

For each value of $\textrm{Wo}_0$, the closed loop traced in ($h,F_{sq}$) plane is a direct consequence of plotting the squeezing force (pressure) parametrically against the gap height $h(t)=1+\eta \cos{t}$ (see figures. \ref{Force vs ht diff Wo less eq 1}-\ref{Force vs ht diff Wo grtr than 1}). The structure of the loop is a piriform like curve (often referred to as a hysteresis loop), which is represented by
$$\frac{\left(\frac{F_{sq}}{R (4-3h)}- \frac{h-1}{\eta} \sin(\Theta)\right)^{2} }{\cos^2(\Theta)} +\frac{(h-1)^2}{\eta^2}=1,$$ where $\Theta$ is the phase-lag (see section \ref{Teardrop subsection} for details). For $\textrm{Wo}_0 \ll 1$, we get $\Theta \approx 0$, for which the loop is nearly symmetric and all three curves merge into a single loop because unsteady inertial effects are negligible (see figure \ref{Force vs ht diff Wo less eq 1}). In this case, $\Delta F_{sq}$ remains the same. As $\textrm{Wo}_0$ increases, the loop becomes progressively more tilted and elongated, accompanied by an increase in its enclosed area and $\Delta F_{sq}$ changes significantly (see figure \ref{Force vs ht diff Wo grtr than 1}). This behavior can be attributed to the increasing phase difference between the squeezing force and the wall velocity at higher $\textrm{Wo}_0$. In this case, $\Theta \ne 0$, and hence $F_{sq}$ changes prominently with $\textrm{Wo}_0$. As shown in figure \ref{Pressure vs t diff High Wo}, the extrema of the pressure  for high $\textrm{Wo}_0$ (squeezing force) occur progressively earlier relative to those of low $\textrm{Wo}_0$. Consequently, the ($h, F_{sq}$) trajectory encloses a broader area, resulting a more pronounced hysteretic response. The area enclosed by the hysteresis loop represents the energy dissipated during each complete cycle, consisting of the squeezing stroke ($h$ decreasing) and opening stroke ($h$ increasing).

%%%%%%%%%%%%%%%%%%%%%%%%%%%%%%%%%%%%%%%%%%%%%%%%%%%%%%%%%%%%%%%%%%%%%%%%%%%%%

\begin{figure}
    \centering
    \subfigure[$\textrm{Wo}_0=1$]{\label{Pressure vs t diff eta Wo 1}\includegraphics[height=1.7 in, width=1.9 in]{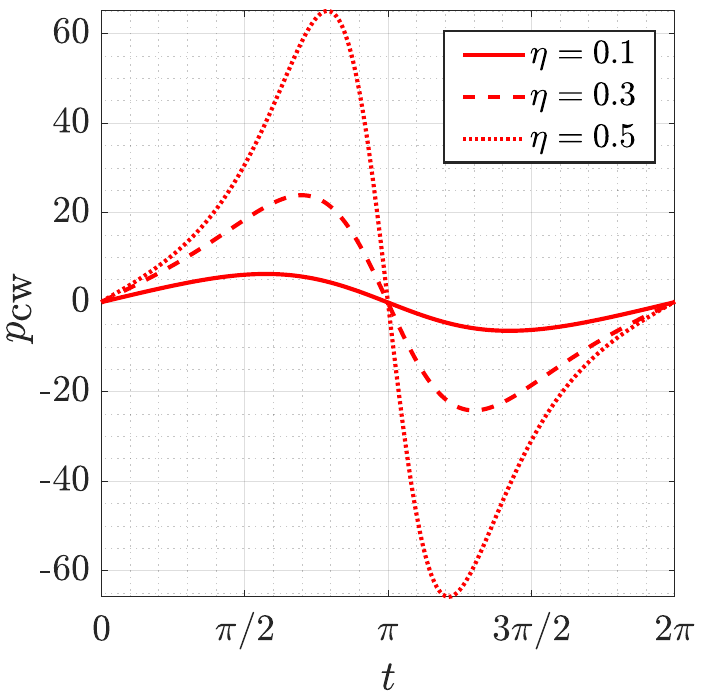}}
    \subfigure[$\textrm{Wo}_0=10$]{\label{Pressure vs t diff eta Wo 10}\includegraphics[height=1.7 in, width=1.9 in]{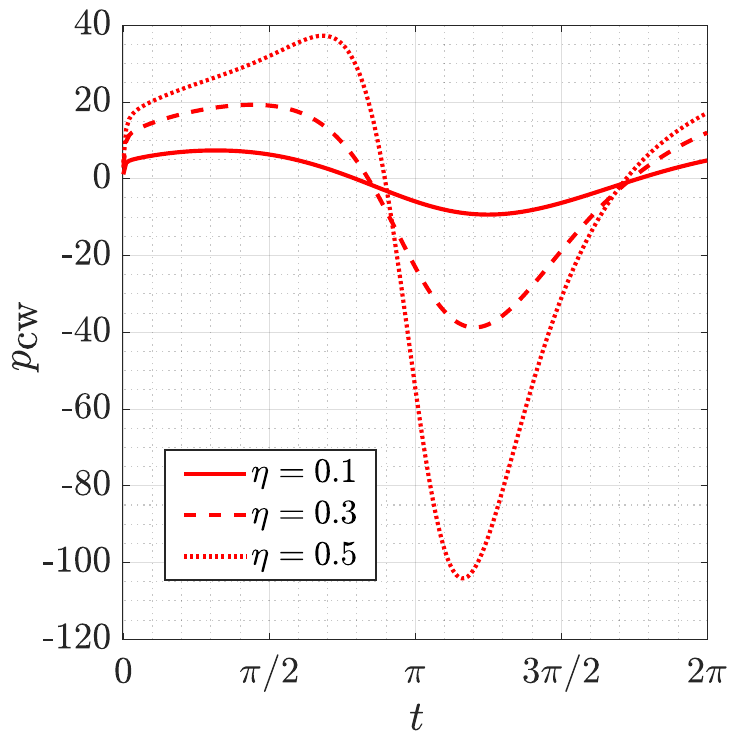}}
    \subfigure[$\textrm{Wo}_0=1$]{\label{Force vs ht diff eta Wo 1}\includegraphics[height=1.7 in, width=1.9 in]{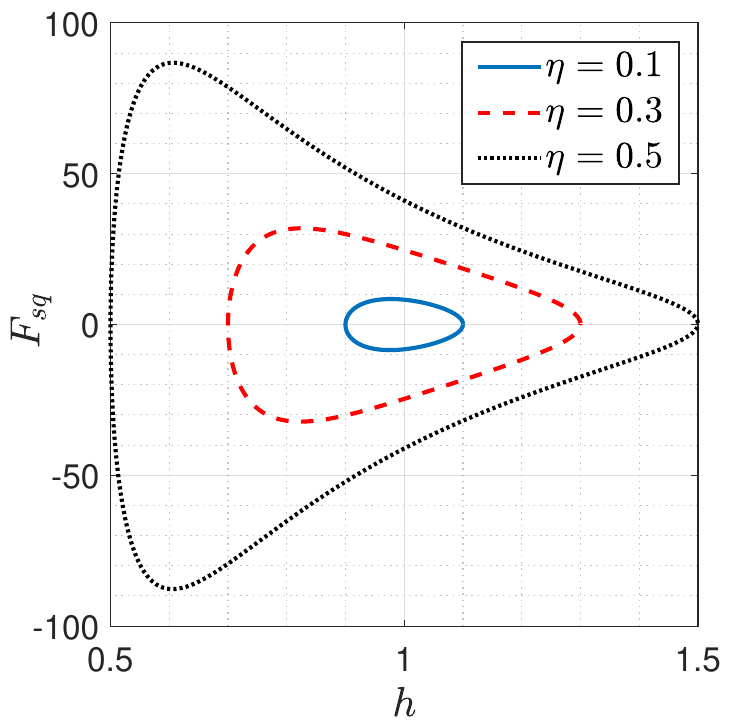}}
    \subfigure[$\textrm{Wo}_0=10$]{\label{Force vs ht diff eta Wo 10}\includegraphics[height=1.7 in, width=1.9 in]{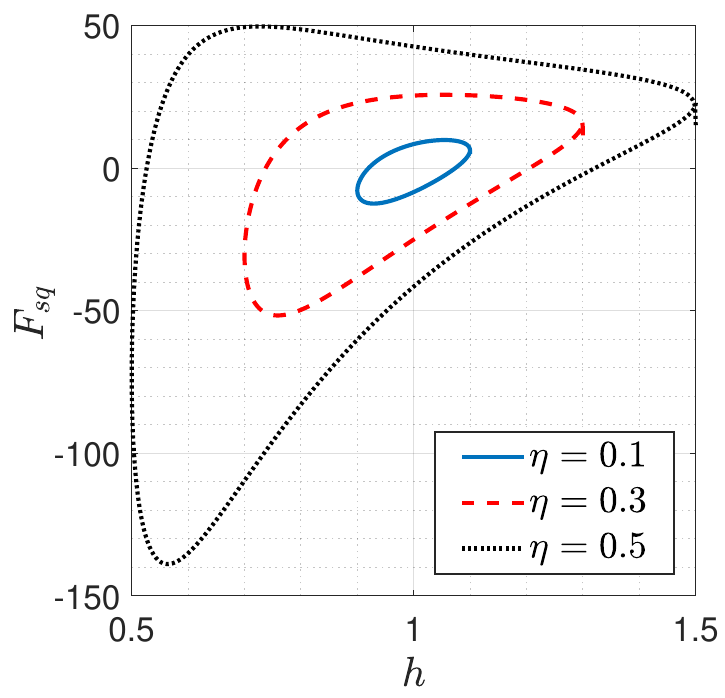}}
    \caption{(a,b) Temporal pressure distribution and (c,d) Force-height ($F_{sq}$-$h$) phase portraits for different amplitude parameter ($\eta$) when the parameter values are $\lambda=1$, $\theta=0$, $\alpha_{0}=10$, $M=1$.}
    \label{Pressure vs t and force vs ht diff eta}
\end{figure}

In figures \ref{Pressure vs t diff eta Wo 1}-\ref{Pressure vs t diff eta Wo 10}, we show the pressure response in a full oscillation cycle for different oscillation amplitudes, $\eta$. Here, figure \ref{Pressure vs t diff eta Wo 1} presents the case $\textrm{Wo}_0=1$, and the corresponding result for $\textrm{Wo}_0=10$ is shown in figure \ref{Pressure vs t diff eta Wo 10}. For $\textrm{Wo}_0=1$, the pressure response exhibits a periodic oscillation with an approximately antisymmetric fashion over a full cycle. As the oscillation amplitude increases from $0.1$ to $0.5$, the amplitude of the pressure response increases significantly, mainly because of increased wall velocity associated with larger oscillation amplitude. However, the phase of the pressure response remains almost unchanged with increasing $\eta$. Thus, at relatively low $\textrm{Wo}_0$, the effect of increasing the oscillation amplitude is primarily to increase the amplitude of the pressure response without significantly altering its temporal phase. On the other hand, for $\textrm{Wo}_0=10$, the pressure response is markedly different from near-antisymmetric pattern seen at $\textrm{Wo}_0=1$. The amplitude and phase of the pressure response  show larger variations with $\eta$, indicating a more pronounced effect of the transient inertia. Specifically, as $\eta$ increases, the magnitude of suction pressure is much larger than that of compressive pressure. This pronounced asymmetry emphasizes the growing role of transient inertial effects in oscillatory squeezing.

Figures \ref{Force vs ht diff eta Wo 1}-\ref{Force vs ht diff eta Wo 10} shows the $F_{sq}$-$h$ trajectories for one full oscillation cycle. For $\textrm{Wo}_0=1$, the trajectories form piriform-shaped hysteresis loop, which remain approximately symmetric, and the enclosed area expands with increasing $\eta$ (see figure \ref{Force vs ht diff eta Wo 1}). Therefore, increasing the oscillation amplitude leads to a stronger force response and greater energy dissipation in each cycle. However, for the relatively high Womersley number $\textrm{Wo}_0=10$, the symmetry of the hysteresis loop is lost, and the trajectories become significantly elongated, as shown in figure \ref{Force vs ht diff eta Wo 10}.

%%%%%%%%%%%%%%%%%%%%%%%%%%%%%%%%%%%%%%%%%%%%%%%%%%%%%%%%%%%%%%%%%%%%%%%%%%%%%%%%%%%%%%%%%%%%%%%%%%%%

\begin{figure}
    \centering
    \subfigure[$\textrm{Wo}_{0}=1$]{\label{Pressure vs t diff lambda Wo 1}\includegraphics[height=1.7 in, width=1.9 in]{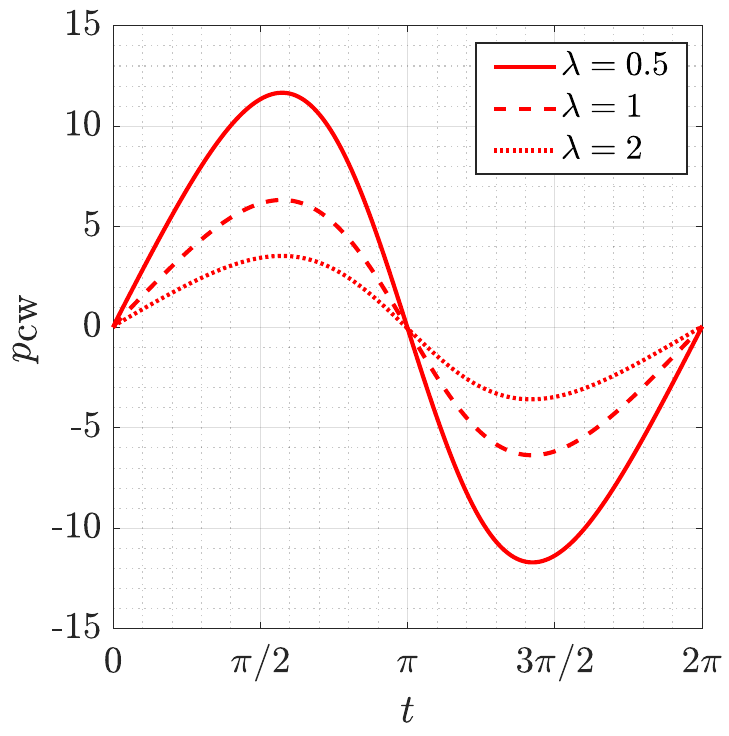}}
    \subfigure[$\textrm{Wo}_{0}=10$]{\label{Pressure vs t diff lambda Wo 10}\includegraphics[height=1.7 in, width=1.9 in]{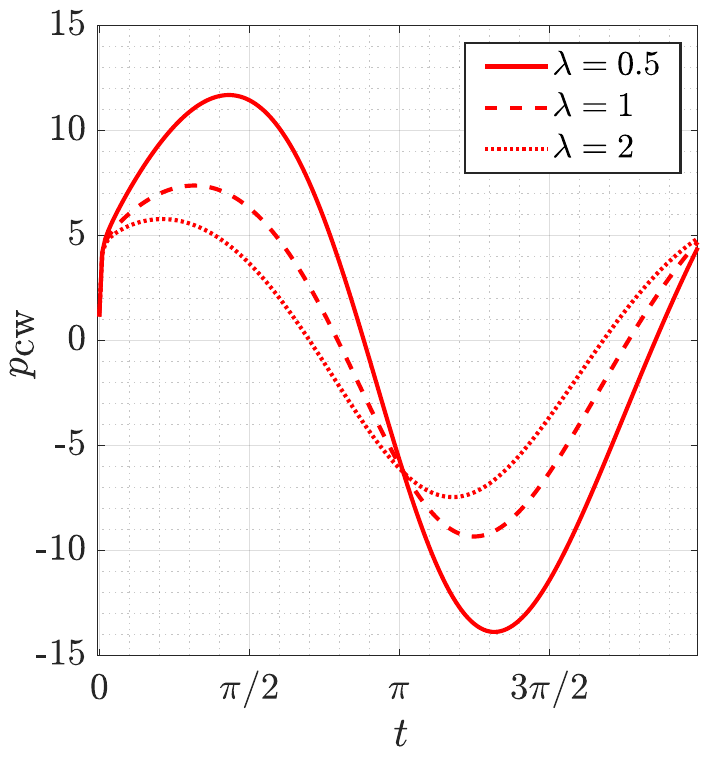}}
    \subfigure[$\textrm{Wo}_{0}=1$]{\label{Force vs ht diff lambda Wo 1}\includegraphics[height=1.7 in, width=1.9 in]{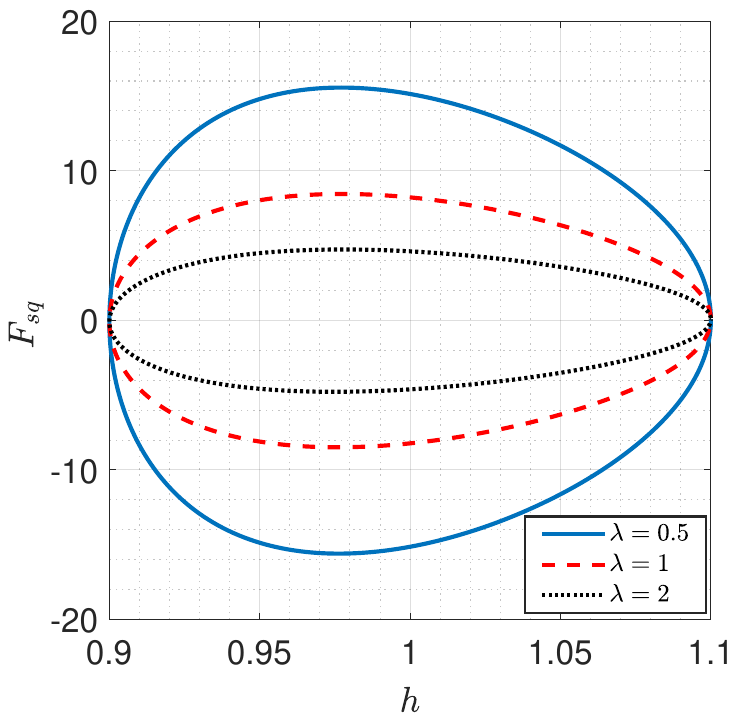}}
    \subfigure[$\textrm{Wo}_{0}=10$]{\label{Force vs ht diff lambda Wo 10}\includegraphics[height=1.7 in, width=1.9 in]{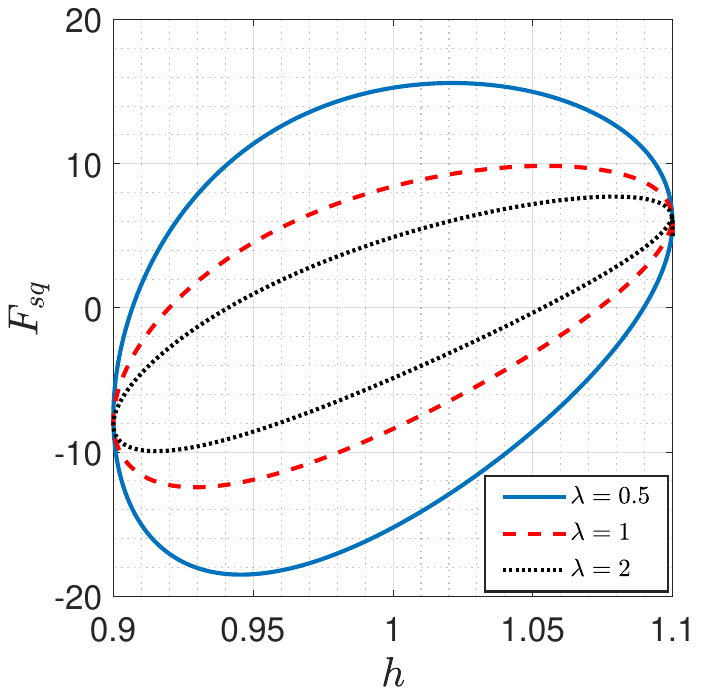}}
    \caption{(a,b) Temporal pressure distribution and (c,d) Force-height ($F_{sq}$-$h$) phase portraits for different anisotropic permeability ratio ($\lambda$) when the parameter values are $\eta=0.1$, $\alpha_{0}=10$, $M=1$, $\theta=0$.}
    \label{Pressure vs t and force vs ht diff lambda}
\end{figure}

Figures \ref{Pressure vs t diff lambda Wo 1}-\ref{Pressure vs t diff lambda Wo 10} show the pressure distribution in the first period of oscillation for different anisotropic permeability ratios, $\lambda$, in which figure \ref{Pressure vs t diff lambda Wo 1} shows it when $\textrm{Wo}_0=1$ and figure \ref{Pressure vs t diff lambda Wo 10} shows the same when $\textrm{Wo}_0=10$. We observe that the pressure curve $p_{\textrm{cw}}$ follows almost a sinusoidal pattern, with a decrease in amplitude as $\lambda$ increases. However, corresponding to different $\lambda$, the curves remain almost in the same phase as the velocity of the wall, i.e., $\eta \sin{t}$ (see figure \ref{Pressure vs t diff lambda Wo 1}). We see that as the anisotropic permeability ratio increases, the piston requires a smaller amount of pressure to generate oscillatory squeezing flow. On the other hand, for relatively large $\textrm{Wo}_0$, the pressure deviates from following the sinusoidal curve, where the amplitude and phase both varies with $\lambda$ (see figure \ref{Pressure vs t diff lambda Wo 10} ). We see that in this case the expansion phase generates a higher suction (negative) pressure than the corresponding compressive (positive) pressure, indicating a stronger transient inertial response. In both cases, the corresponding pressure magnitude increases with decreasing anisotropic permeability ratio. This occurs when a lower $\lambda$ results in a more efficient vertical permeability compared to horizontal permeability, leading to increased resistance due to the more fluid buildup in the porous medium.

The effect of anisotropic permeability ratio ($\lambda$) on the force-height ($F_{sq}$-$h$) phase portraits is presented in figures. \ref{Force vs ht diff lambda Wo 1}-\ref{Force vs ht diff lambda Wo 10}. For $\textrm{Wo}_0=1$, the $F_{sq}$-$h$ phase trajectories form nearly symmetric closed loops (see figure \ref{Force vs ht diff lambda Wo 1}), with enclosed area reduces as $\lambda$ increases. The maximum loop area is obtained for $\lambda=0.5$, indicating the highest energy dissipation per oscillation cycle compared to $\lambda=1$ and $2$. For $\lambda=0.5$, the enhanced resistance  also promotes faster attenuation of the transient response, allowing the flow field to attain a periodic stable state more rapidly (see figure \ref{u vs ht diff lambda}). For the relatively high Womersley number, $\textrm{Wo}_0=10$, the phase trajectories become slightly elongated and lose their symmetric character due to the stronger influence of transient inertia (see figure \ref{Force vs ht diff lambda Wo 10}). The energy dissipation per cycle decreases with increasing $\lambda$, that is, an increase in horizontal permeability. The enhanced horizontal permeability facilitates fluid seepage during both the compression and decompression phases, hence reducing the resistance to fluid motion and lowering the energy dissipated per cycle.

%%%%%%%%%%%%%%%%%%%%%%%%%%%%%%%%%%%%%%%%%%%%%%%%%%%%%%%%%%%%%%%%%%%%%%%%%%%%%%%%%%%%%%%%%%%%%%%%%%%%%%%%%%%%%%%%%%

\begin{figure}
    \centering
    \subfigure[$\textrm{Wo}_{0}=1$]{\label{Pressure vs t diff alpha0 Wo 1}\includegraphics[height=1.7 in, width=1.9 in]{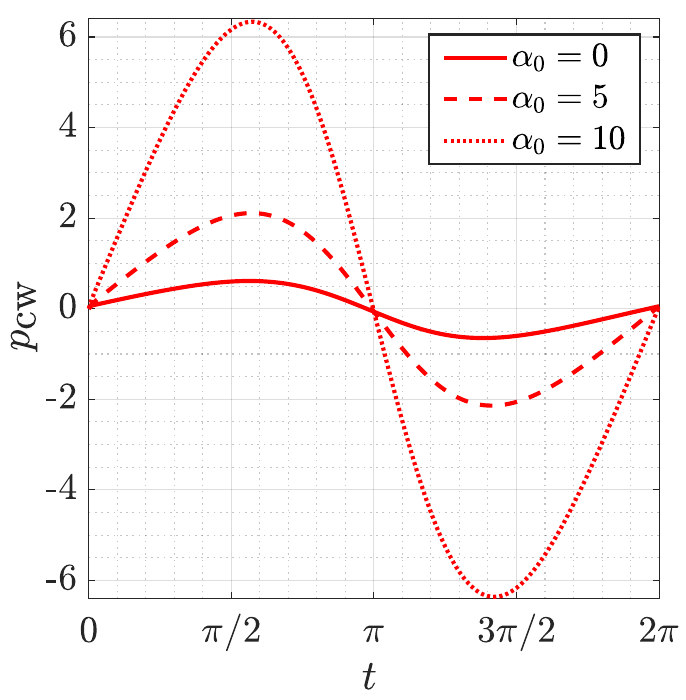}}
    \subfigure[$\textrm{Wo}_{0}=10$]{\label{Pressure vs t diff alpha0 Wo 10}\includegraphics[height=1.7 in, width=1.9 in]{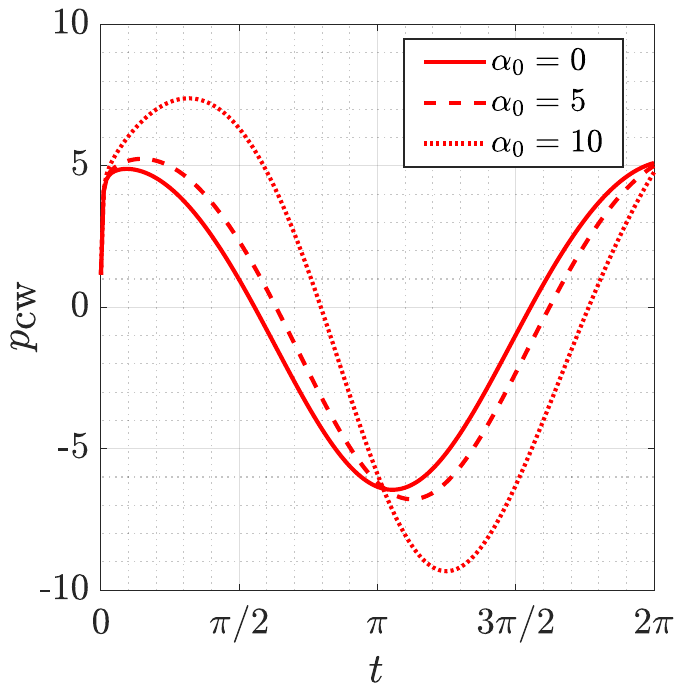}}
    \subfigure[$\textrm{Wo}_{0}=1$]{\label{Force vs ht diff alpha Wo 1}\includegraphics[height=1.7 in, width=1.9 in]{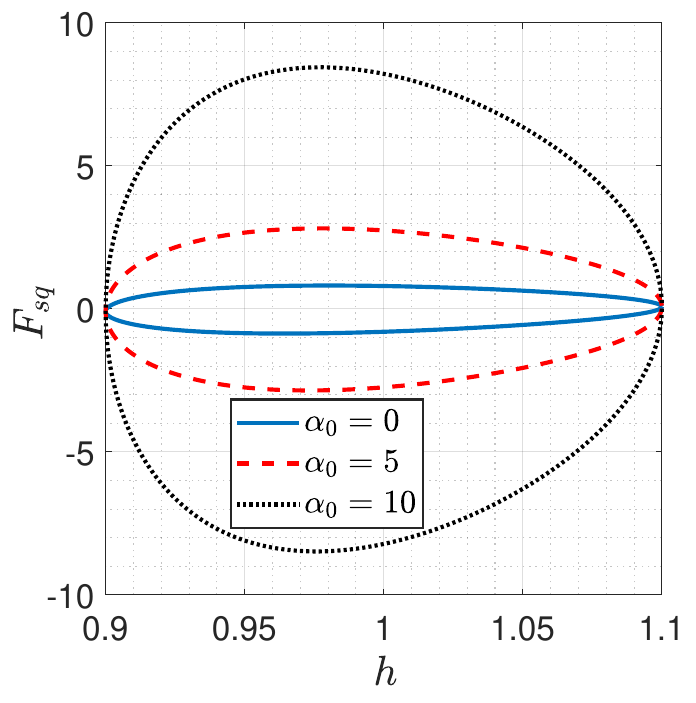}}
    \subfigure[$\textrm{Wo}_{0}=10$]{\label{Force vs ht diff alpha Wo 10}\includegraphics[height=1.7 in, width=1.9 in]{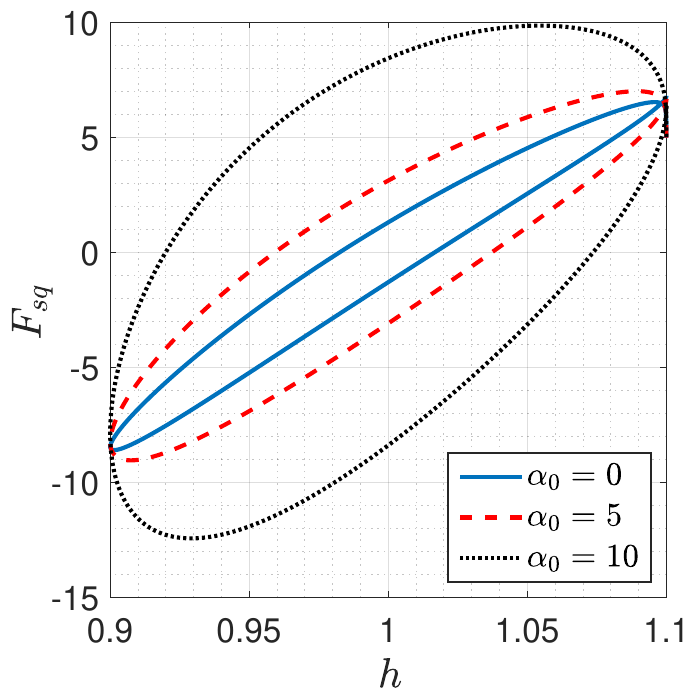}}
    \caption{(a,b) Temporal pressure distribution and (c,d) Force-height ($F_{sq}$-$h$) phase portraits for different inverse permeability ($\alpha_{0}$) when the parameter values are $\eta=0.1$, $M=1$, $\theta=0$, $\lambda=1$.}
    \label{Pressure vs t force vs ht diff alpha0}
\end{figure}

To discuss the impact of the presence of porous media compared to the situation in which only pure fluid is present in the gap region, we have plotted the pressure distribution for different inverse permeability parameter $\alpha_0$ in figures \ref{Pressure vs t diff alpha0 Wo 1}-\ref{Pressure vs t diff alpha0 Wo 10}. We see that when $\textrm{Wo}_0=1$, the pressure response follows almost a sinusoidal pattern, where initially it start from close to zero and drops back to zero on completion of one full cycle (see figure \ref{Pressure vs t diff alpha0 Wo 1}). As $\alpha_0$ increases, the Darcy drag becomes stronger, and less fluid can seep during the compression and decompression phases. The higher resistance provides higher damping than pure-fluid gap, which leads to faster decay of the transient response and allows the system to reach a periodic steady state condition more rapidly. For $\textrm{Wo}_0=10$, the pressure response deviates significantly from sinusoidal behavior, and a considerable phase shift takes place when changes in $\alpha_0$ occur (see figure \ref{Pressure vs t diff alpha0 Wo 10}). 

The size of the force-height ($F_{sq}$-$h$) hysteresis loop increases remarkably with the increase of $\alpha_0$ from $0$ to $10$, indicating the substantial increase of magnitude of the squeezing force (see figures \ref{Force vs ht diff alpha Wo 1} and \ref{Force vs ht diff alpha Wo 10}). This behavior can be explained by the increased resistance to fluid motion, which demands a larger force to drive oscillatory compression and decompression. Note that $\alpha_0$ characterizes the resistance associated with the porous medium. Thus, the enclosed area of the $F_{sq}$-$h$ loop enlarges with $\alpha_0$ that implies larger energy dissipation per oscillation cycle. The loop maintains almost symmetry for different values of $\alpha_0$ for $\textrm{Wo}_0=1$ (see figure \ref{Force vs ht diff alpha Wo 1}). In contrast, when $\textrm{Wo}_0=10$, the transient inertial contribution strengthens compared to the viscous forces, leading to a tilted force-gap loop (see figure \ref{Force vs ht diff alpha Wo 10}).

\subsection{Sensitivity to the permeability-porosity correlation}

\begin{figure}
\begin{center}
{\includegraphics[height=2.2 in, width=2.5 in]{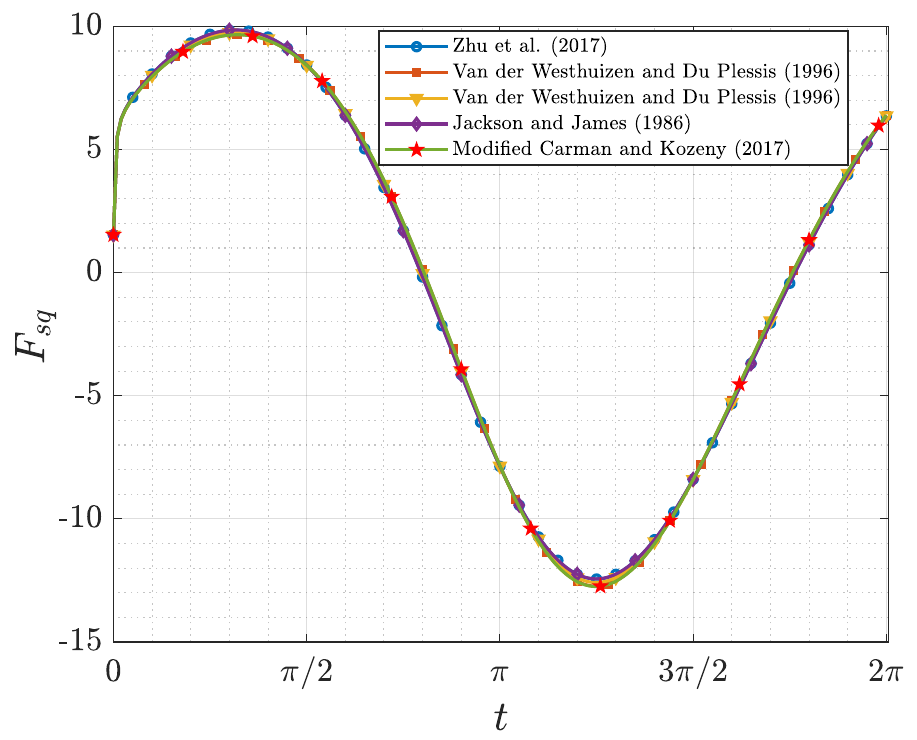}}\hspace{0.1in}
\caption{Squeezing force for different porous media model when the parameter values are $M = 1$, $\eta = 0.1$, $\textrm{Wo}_0=10$,$ \alpha_0 = 10$, $\theta= 0$, $\lambda = 1$.} \label{Figure different porous medium}
\end{center}
\end{figure}

To assess the sensitivity of the results to the choice of permeability-porosity correlation, a comparative analysis based on several empirical and theoretical relationships is presented in figure \ref{Figure different porous medium}. In this figure, the squeezing force is plotted as a function of time for all different permeability-porosity correlations. A good agreement is observed among all the considered correlations, indicating that the overall squeezing force response is relatively insensitive to the specific permeability-porosity relationship adopted. Although the present study employs the correlation proposed by \cite{Zhu2017examination}, the close agreement among the different models suggests that the observed features are primarily governed by the kinematics of wall motion and the bulk resistance of the porous medium, rather than by the specific microscopic dependence of permeability on local porosity variations induced by compression.

%%%%%%%%%%%%%%%%%%%%%%%%%%%%%%%%%%%%%%%%%%%%%%%%%%%%%%%%%%%%%%%%%%%%%%%%%%%%%%%%%%%%%%%%%%%%%%%%%%%
%%%%%%%%%%%%%%%%%%%%%%%%%%%%%%%%%%%%%%%%%%%%%%%%%%%%%%%%%%%%%%%%%%%%%%%%%%%%%%%%%%%%%%

\subsection{Comparison between numerical and perturbation solutions}

In this section, we compare the numerical solution with the analytical solution obtained in subsection \ref{Perturbation solution} for the low Womersley number regime, where transient inertial effects are negligible. The comparison serves two purposes: first, to validate numerical solution for representative parameter regimes; and second, to identify the range of parameters beyond which the transient inertial effects became significant and therefore cannot be neglected. In the previous section, we observe that the $F_{sq}$-$h$ trajectory forms a piriform-like loop as the gap height undergoes one complete oscillation cycle. Although the trajectory may not form an exactly closed loop during the first-oscillation period, it gradually converges to a self-repeating closed loop over subsequent periods (see subsection \ref{Velocity height phase portraits}). In this analysis, we focus on the first oscillation period and treat the resulting trajectory as approximately closed.

%the effect of different parameters on the area enclosed by the force-height loop is analyzed. To enable comparative analysis, the loop area is evaluated both by numerical and perturbation solutions. We have seen a strong correlation between the numerical and approximation solutions.

%%%%%%%%%%%%%%%%%%%%%%%%%%%%%%%%%%%%%%%%%%%%%%%%%%%%%%%%%%%%%%%%%%%%%%%%%%%%%%%%%%%%%%%%%%%%%%%%%%%%%%%%%%%%

\begin{figure}
\begin{center}
{\includegraphics[height=2.2 in, width=2.2 in]{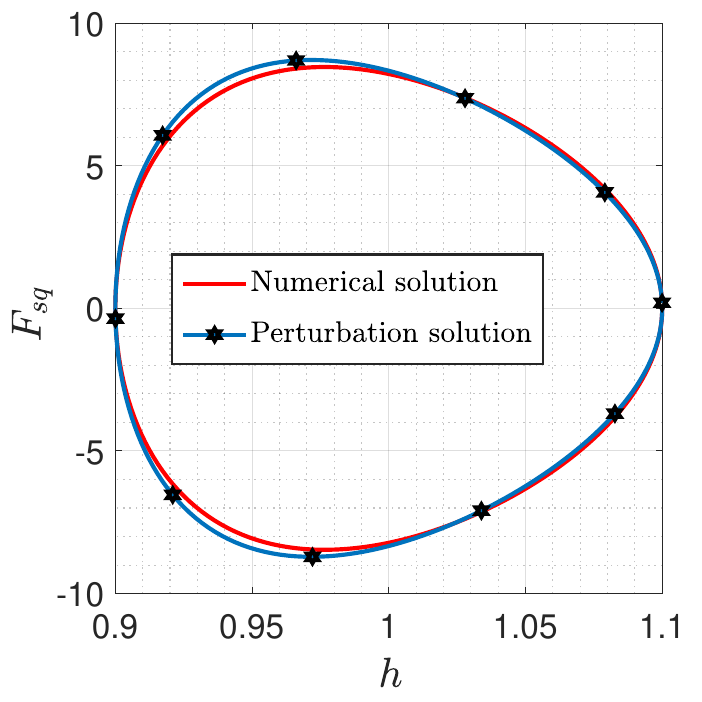}}\hspace{0.1in}
\caption{Comparison between numerical and perturbation solution of force-height hysteresis loop for the parameters $\textrm{Wo}_0=0.1$, $\eta=0.1$, $\alpha_0=10$, $\lambda=1$, $\theta=0$, $M=1$.} \label{Comparison of Fsq between numerical and perturbation solution}
\end{center}
\end{figure}

In figure \ref{Comparison of Fsq between numerical and perturbation solution}, we present $F_{sq}$-$h$ parametric plot obtained for $\textrm{Wo}_0=0.1$, $\eta=0.1$, $\alpha_0=10$, $\lambda=1$, $\theta=0$ and $M=1$ and compared with the perturbation solution given in Eq. (\ref{Force parametric form 2}) of subsection (\ref{Teardrop subsection}). The resulting curve exhibits a piriform shaped profile, which can be expressed as 
\begin{equation}
\frac{\left(\frac{F_{sq}}{R (4-3h)}- \frac{h-1}{\eta} \sin(\Theta)\right)^{2} }{\cos^2(\Theta)} +\frac{(h-1)^2}{\eta^2}=1,
\end{equation}
where $\textrm{Wo} \ll 1$ and $\eta \ll 1$.
The numerical results show good agreement with the corresponding approximate solution in the low-frequency and small amplitude regime.

%The force-height hysteresis loop ($F_{sq}-h$) is presented in Fig. \ref{Comparison of Fsq between numerical and perturbation solution} for showing a comparative analysis between the numerical solution and the perturbation solution. Since the perturbation approximation solution is valid only for low Womersley numbers, we have taken the parameter values as $\textrm{Wo}_0=0.1$, $\eta=0.1$, $\alpha_0=10$, $\lambda=1$, $\theta=0$, $M=1$. We can observe that the results show qualitatively good agreement between the numerical and perturbation solutions, which validates the results presented in section \ref{Perturbation solution}.

%%%%%%%%%%%%%%%%%%%%%%%%%%%%%%%%%%%%%%%%%%%%%%%%%%%%%%%%%%%%%%%%%%%%%%%%%%%%%%%%%%%%%%%%%%%%%%%%%%%%%%%%%%%%%%%%%%%%%%%%%%%%%

\begin{figure}
    \centering
    \subfigure[]{\label{Wo vs area}\includegraphics[height=2.1 in, width=2.2 in]{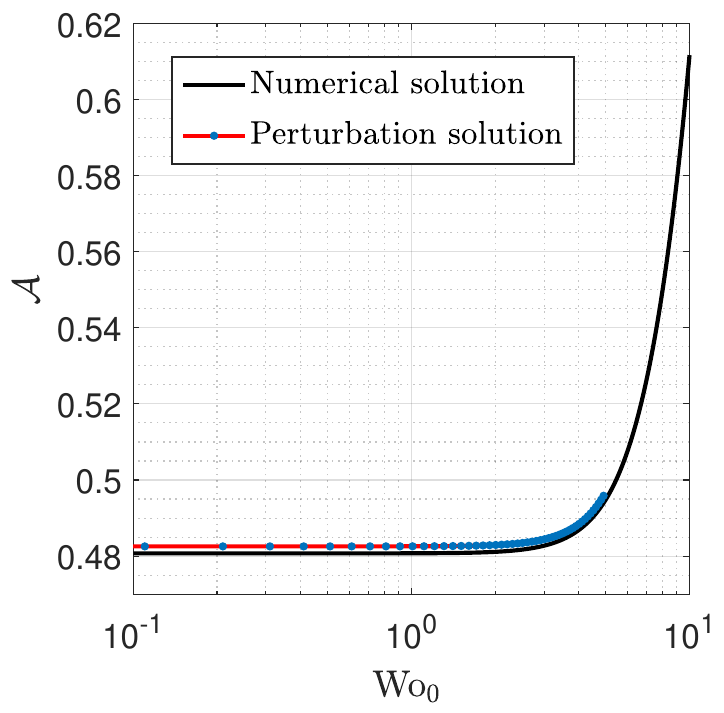}}
    \subfigure[]{\label{eta vs area}\includegraphics[height=2.1 in, width=2.2 in]{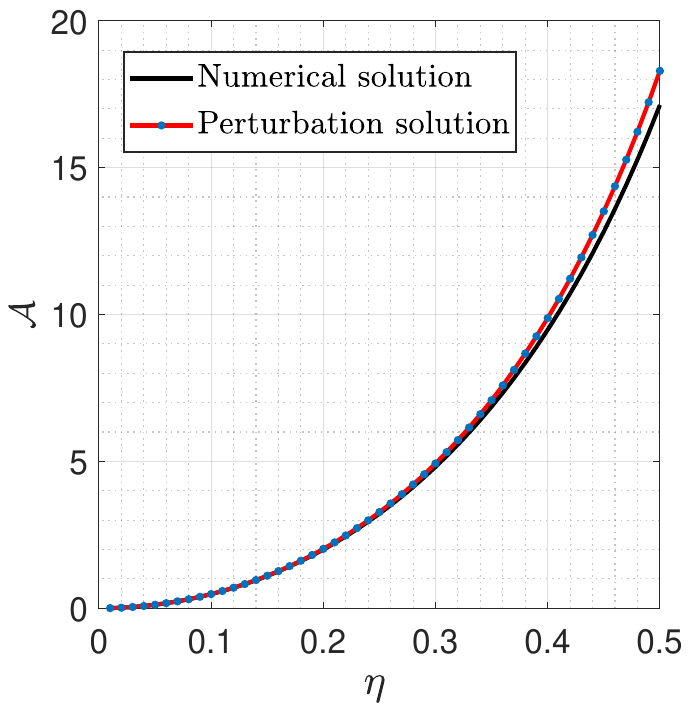}}
    \caption{Effect of (a) $\textrm{Wo}_{0}$ when $\eta=0.1$ and (b) $\eta$ when $\textrm{Wo}_{0}=0.1$ on hysteresis area for the parameter values $\lambda=1$, $\theta=0$, $\alpha_{0}=3$, $M=1$.}
    \label{Wo and eta vs area}
\end{figure}

The area $\mathcal{A}$ of the hysteresis loop, as given by Eq. (\ref{Area of loop}), can be considered as a measure of energy dissipation in one complete cycle of oscillation (see, e.g. \cite{Koeller1984biomechanical}). The variations of the loop area with oscillation frequency $\textrm{Wo}_{0}$ for $\lambda=1$, $\theta=0$, $\alpha_0=3$, $M=1$ and $\eta=0.1$ is shown in figure \ref{Wo vs area}. The loop area remains unchanged for $\textrm{Wo}_0 \lesssim 1$. This implies that energy dissipation is relatively insensitive to the oscillation frequency in this regime. However, for $\textrm{Wo}_0>1$, the loop area increases progressively with $\textrm{Wo}_0$. In this regime, the fluid cannot respond instantaneously to the fast change in gap height. The pressure response then gradually lagging behind the wall motion, leading to a wider hysteresis loop and thus more energy dissipated per cycle. We observe that the numerical and perturbation solutions show good agreement in the low $\textrm{Wo}_0$ regime, as shown in figure \ref{Wo vs area}.
Figure \ref{eta vs area} illustrates the effect of squeezing height (oscillation amplitude) $\eta$ on the enclosed loop area. It is observed that the loop area increases with $\eta$, as a larger oscillation amplitude produces a larger variation in gap height and consequently a wider force-gap hysteresis loop. For $\eta \lesssim 0.3$, the numerical results show good agreement with the perturbation solution and start to deviate when $\eta > 0.3$. This deviation is expected because the perturbation solution presented in subsection \ref{Perturbation solution} is derived under the assumption $\eta \ll 1$ (see Eq. (\ref{Force parametric form})), and hence its accuracy gradually decreases as the oscillation amplitude increases.

\section{Summary and conclusions}

The periodic stability of oscillatory squeezing flow in a channel is investigated when the channel is filled with an anisotropic porous medium. We assumed that the permeability of the porous medium varies with compression, while the deformation of the solid skeleton remains negligible.
Since, in the case of oscillatory squeezing, both the Womersley number, $\textrm{Wo} \equiv \textrm{Wo}(h(t))$, and inverse permeability, $\alpha \equiv \alpha(h(t))$, depend explicitly on the time-dependent gap height, so the resulting governing equations are analytically intractable, which we solve numerically using the method of lines. Furthermore, for low-frequency oscillations, an asymptotic solution is derived using the regular perturbation method. We begin by illustrating the oscillatory response of the flow field through the evolution of the pressure distribution over a complete oscillation cycle, presenting compression and expansion phases at different time instances. The corresponding streamlines are then presented to visualize and elucidate the flow pattern at different transition phases. The velocity-height phase portrait is presented to examine the transient response of the flow field. It is shown that, after a few oscillation cycles, the system evolves toward a self-repeating, time-periodic stable state, characterized by a closed limit cycle. A comparison with the clear flow case ($\alpha_0=0$) shows that the presence of the porous medium ($\alpha_0=10$) significantly accelerates the decay of transient effects, enabling the flow field to attain its periodic stable state more rapidly. The anisotropy of the porous medium plays a significant role in the stabilization of the flow field. It is shown that the system attains its time-periodic stable state more rapidly when vertical permeability is higher than the horizontal permeability.
The convergence toward the self-repeating stable state is presented by calculating the root mean square relative difference (r.m.s.) between consecutive cycles. In particular, when the vertical permeability is twice the horizontal permeability (i.e., $\lambda=0.5$), the convergence to the periodic stable state occurs faster at $N \ge 3$ compared to $\lambda=1,2$.
To characterize the dissipative response of the system, the force-height ($F_{sq}$-$h$) phase portrait is presented. The resulting trajectory exhibits a piriform-like shape, which is referred to as the hysteresis loop. It is shown that the presence of the porous medium produces a larger loop compared to the corresponding clear flow case, indicating enhanced energy dissipation and a stronger dissipative response. For low $\textrm{Wo}_0$, the hysteresis loop is nearly symmetric; however, as $\textrm{Wo}_0$ increases, the loop progressively becomes asymmetric, reflecting the increasing influence of inertial effects on the oscillatory flow. We showed that for large $\textrm{Wo}_0$, the magnitude of the suction pressure is much larger than that of compressive pressure.
Compared with the clear-flow case, the porous medium exhibits a shorter spiral tail in the $F_{sq}$-$h$ loop, indicating that the transient response persists for a shorter duration. The loop area decreases with an increasing anisotropic permeability ratio ($\lambda$), leading to reduced energy dissipation per cycle. The change in the $F_{sq}$-$h$ loop area ($\mathcal{A}$) with the Womersley number ($\textrm{Wo}_0$) and the oscillatory amplitude parameter ($\eta$) is examined and a comparison between the numerical and perturbation solutions is presented for validation of this study. 
The results of the present study could provide important information to many biological and biomechanical applications, especially regarding brain response to translational impacts with the presence of cerebrospinal fluid (CSF) in the porous subarachnoid space (SAS) (see \cite{Lang2024modeling}) as well as the internal biomechanics of the intervertebral disc (IVD) under cyclic loading \cite{Johannessen2004intervertebral, Riches2002internal}.
The IVD is a fibrous, porous, fluid-saturated structure that experiences repeated deformation and fluid redistribution under cyclic loading. The arachnoid trabeculae (AT) in the subarachnoid space (SAS) have a complex porous architecture and are important in regulating the mechanical response of the brain and reducing excessive brain motion during impact.
The present work provides a useful theoretical framework to study the role of anisotropic porous structures in biomechanical systems. Within the framework of brain biomechanics, it may provide insight into the effect of the porous architecture of the AT and the surrounding CSF environment on fluid-mediated damping and the dynamic response of the brain during impacts. Similarly, for the IVD, the framework may help to clarify the role of anisotropic porous properties on fluid redistribution, energy dissipation, and mechanical response under cyclic loading.

%\bigskip
\bibliographystyle{unsrt}
\bibliography{sample}

\end{document}